\documentclass[pdflatex,sn-mathphys-num]{sn-jnl}

\usepackage{graphicx}%
\usepackage{multirow}%
\usepackage{amsmath,amssymb,amsfonts}%
\usepackage{amsthm}%
\usepackage{mathrsfs}%
\usepackage[title]{appendix}%
\usepackage[dvipsnames]{xcolor}%
\usepackage{textcomp}%
\usepackage{manyfoot}%
\usepackage{booktabs}%
\usepackage{algorithm}%
\usepackage{algorithmicx}%
\usepackage{algpseudocode}%
\usepackage{listings}%

\usepackage{tikz}
\usetikzlibrary{arrows.meta,calc,positioning}
\usepackage{pgfplots}
\pgfplotsset{compat=1.16}

\definecolor{famA}{rgb}{0,0,0}   
\definecolor{famB}{HTML}{009E73} 
\definecolor{famC}{HTML}{D55E00} 
\definecolor{darkred}{rgb}{0.6,0,0} 

\tikzset{hv/.style={circle,draw,fill=white,inner sep=0pt,minimum size=12pt,font=\scriptsize},
  hvs/.style={circle,draw,fill=white,inner sep=0pt,minimum size=9pt,font=\tiny}}

\newcommand{\HE}[3][famA]{\draw[line width=1.4pt,#1] (#2)--(#3);}
\newcommand{\HT}[4][famA]{\filldraw[draw=#1,fill=#1!22,line width=1pt,line join=round] (#2)--(#3)--(#4)--cycle;}
\newcommand{\HQ}[5][famA]{\filldraw[draw=#1,fill=#1!22,line width=1pt,line join=round] (#2)--(#3)--(#4)--(#5)--cycle;}

\newcommand{\sqc}{\coordinate (p1) at (0,1); \coordinate (p2) at (1,1); \coordinate (p3) at (1,0); \coordinate (p4) at (0,0);}
\newcommand{\sqv}[1][hv]{\foreach \i in {1,2,3,4} \node[#1] at (p\i) {\i};}

\newcommand{\chain}[4]{\begin{scope}[shift={#2},rotate=#3,scale=1.5]\draw[#1,thick,line join=round] plot[mark=*,mark size=1.6pt,mark options={fill=white}] coordinates {#4};\fill[#1] (0,0) circle (1.5pt);\end{scope}}

\newcommand{\kB}{k_\mathrm{B}}
\newcommand{\qint}{q_\mathrm{int}}
\newcommand{\ee}{\mathrm{e}}
\newcommand{\dd}{\mathrm{d}}
\newcommand{\mbr}{\mathbf{r}}

\begin{document}

\title[Quantum $B_n$ for atoms and molecules]{Quantum virial coefficients of atoms and molecules from a diagrammatic expansion}

\author*[1]{\fnm{Giovanni} \sur{Garberoglio}}\email{garberoglio@ectstar.eu}
\author*[2]{\fnm{Robert} \sur{Hellmann}}\email{robert.hellmann@hsu-hh.de}

\affil*[1]{\orgdiv{European Centre for Theoretical Studies in Nuclear Physics and Related Areas
    (ECT*)}, \orgname{Fondazione Bruno Kessler}, \orgaddress{\street{via delle Tabarelle 286},
    \city{Trento}, \postcode{38122}, \country{Italy}}} 

\affil[2]{\orgdiv{Institut f{\"u}r Thermodynamik}, \orgname{Helmut-Schmidt-Universit{\"a}t/Universit{\"a}t der Bundeswehr Hamburg}, \orgaddress{\street{Holstenhofweg 85}, \city{Hamburg}, \postcode{22043}, \country{Germany}}}

\abstract{We extend the hypertree expansion of Hellmann and Bich for the $n$th virial coefficient
  $B_n$ to quantum systems, using the path-integral formulation with Boltzmann statistics. Our
  quantum generalization reduces to a sum over the proper colorings of the clusters (hyperedges)
  that make up the Hellmann--Bich diagrams, where each color represents an independent ring polymer
  realization. We evaluate this sum efficiently with a tree recursion that introduces no catastrophic
  cancellation. The method applies at any order to atoms and to rigid and flexible molecules; it
  neglects only exchange effects, which matter for helium and hydrogen below about 8~K and 10~K,
  respectively.

  Using state-of-the-art two-, three-, and four-body potentials, we compute path-integral and
  semiclassical values of $B_4$–$B_7$ for ${}^4$He and of $B_5$ and $B_6$ for natural
  neon. Additionally, we report semiclassical values of $B_8$ for ${}^4$He. The four-body
  contribution is not included in the values of $B_6$--$B_8$ for ${}^4$He. The semiclassical
  approximation is adequate for neon, but fails for helium below about 120~K for $B_4$, 270~K
  for $B_5$, and 500~K for $B_6$, and shows deviations of about 1\% up to at least 1000~K for
  $B_7$. Our results agree with literature values of $B_4$, $B_5$, and
  $B_7$ for helium, but show a significant discrepancy for $B_6$.  }


\maketitle

\section{Introduction}\label{sec1}

In recent years, advancements in the development of {\em ab initio} atomic and molecular potential
energy surfaces (PESs) with rigorously assigned uncertainties have resulted in very accurate calculations
of the thermophysical properties of several gases, leading to results of metrological
value~\cite{Review2023}. In the case of helium, the two-body~\cite{Czachorowski2020} and three-body
PESs~\cite{Lang23} are so accurate that virial coefficients computed from them have uncertainties
much smaller than those of the best experimental
determinations~\cite{Czachorowski2020,Garberoglio09,Garberoglio11_improved,Gokul21,Binosi24,Harvey25,Guo26}.
In the case of neon and argon, the virial coefficients obtained from first-principles PESs are of
similar quality to the experimental ones, allowing smooth and physically motivated extensions to
temperature regimes at which no experiment has been
performed~\cite{Hellmann21,Hellmann26_Ne,Cencek2013,Lang24}.

There are several approaches for the calculation of virial coefficients: all start from
well-established principles of statistical mechanics~\cite{Hirschfelder54,Hill56}, but the
implementation details depend on the nature of the particles involved.  In the case of atoms or
rigid molecules, systematic diagrammatic expansions provide well-defined algorithms for the
calculation of virial coefficients of any order. This approach -- traditionally developed by
Ursell~\cite{Ursell27} and Mayer~\cite{Mayer40} -- has more recently been reformulated in an efficient
way by Hellmann and Bich using hypergraphs~\cite{Hellmann11} and by Wheatley and coworkers using a
recursive method~\cite{Wheatley20}. These diagrammatic expansions enable the calculation of virial
coefficients at any order, but are limited to classical atomic or molecular models, with the
possibility of introducing quantum mechanical effects via semiclassical expansions~\cite{FH65}.

In the metrologically relevant case of helium, semiclassical approaches fail at low temperatures
and lead to uncontrolled approximations. In this case, path-integral formulations provide a
systematic way of taking into account quantum-statistical
mechanics~\cite{Fosdick66,Jordan68,Garberoglio09}, including exchange effects at low
temperatures~\cite{Garberoglio11,Garberoglio25}. The path-integral approach also covers
rigid~\cite{Patkowski08,Subramanian17} and flexible~\cite{Garberoglio14,Garberoglio18} molecular
models, and specific implementations have been developed for each of these cases.
There have been several attempts to generalize the systematic diagrammatic expansions for
virial coefficients of arbitrary order to the path-integral formulation, starting from the
pioneering investigations by Shaul and coworkers~\cite{Shaul12}, later extended to the
calculation of the fifth-order virial coefficient of helium~\cite{Schultz19}. However, to
the best of our knowledge, this approach was never formalized in a structured way.

In this paper, we present a systematic approach for the calculation of virial coefficients of any
order, valid for any kind of atomic or molecular model (be it rigid or flexible), subject only to
the limitation of Boltzmann statistics, that is, for temperatures so high that exchange effects are
negligible. In the case of helium, this means temperatures higher than $\approx
8$~K~\cite{Garberoglio11,Binosi24,Guo26}, while for hydrogen this means temperatures higher than
$\approx 10$~K.\footnote{This value supersedes the estimate of $\approx 20$~K that can be inferred
from Ref.~\cite{Garberoglio25}, which was affected by an error in the calculation of the exchange
contribution. Corrected results will be published separately.} For other noble gases -- {\em e.g.}, neon or argon -- and
molecules, Boltzmann statistics accurately covers all temperatures having practical interest.

Our approach starts from the Hellmann--Bich~\cite{Hellmann11} expansion of the $n$th-order virial
coefficient ($B_n$), which has been obtained in a classical framework, and generalizes it to quantum
atoms or molecules. Hellmann and Bich write the classical $B_n$ as a sum of terms represented by
graphs called hypertrees~\cite{Bretto13}, whose hyperedges represent clusters of
molecules, and evaluate each hypertree as a product of cluster integrals. This factorization
requires that the molecule shared by two clusters has no internal degrees of freedom, and it fails
both for flexible molecules and for the ring polymers that represent quantum particles in the
path-integral formulation. We show that the correct $B_n$ is recovered by assigning colors to the
hyperedges and summing over the proper colorings of each hypertree. Each color corresponds to an
independent sample of the internal degrees of freedom of the molecules, so that clusters sharing a
molecule see independent realizations of its internal configuration. The same construction applies to classical flexible molecules and to quantum atoms or
molecules, whatever the number of their internal degrees of freedom.

We use this approach to compute the virial coefficients $B_5$ and $B_6$ of natural neon, as well as the
virial coefficients from $B_4$ to $B_7$ of helium-4. For helium, we also present semiclassical
values of $B_8$. Our results establish the limit of validity of the usual semiclassical approaches
and reveal a discrepancy with published literature values of the sixth virial coefficient of
helium.

\section{Method}
\label{sec:method}

The derivation of the virial expansion begins by considering a system of $N$ identical molecules of mass $M$
occupying a volume $V$ at temperature $T$. Denoting by $Q_N(V,T)$ the canonical partition function
of this system, let us define the functions
\begin{equation}
  \frac{Z_N}{N!} = \frac{Q_N V^N}{Q_1^N} = \frac{Q_N \Lambda^{3N}}{\qint^N},
  \label{eq:ZN}
\end{equation}
where $\Lambda = h / \sqrt{2 \pi M \kB T}$ is the thermal de~Broglie wavelength, $h$ is the Planck
constant, $\kB$ is the Boltzmann constant, and $\qint$ is the partition function of the internal
degrees of freedom of the molecules ($\qint = 1$ in the case of atoms). The grand canonical
partition function $\Xi = \ee^{\beta p V}$, where $p$ is the pressure and $\beta = (\kB T)^{-1}$, enables one to compute the
equation of state~\cite{Mayer40,Hill56}, and we have
\begin{equation}
  \Xi = \sum_{N=0}^\infty Q_N \ee^{\beta \mu N} = \sum_{N=0}^\infty Z_N \frac{z^N}{N!},
  \label{eq:Xi}
\end{equation}
where $\mu$ is the chemical potential and we have defined the activity $z = \ee^{\beta \mu} \qint /
\Lambda^3$.

\subsection{Cluster functions}
\label{sec:b}

In order to obtain an expansion of the pressure $p$ as a function of $z$, let us define the
quantities $b_k$ -- known as the {\em cluster functions} -- as
\begin{equation}
  \Xi \equiv \exp\left(\sum_{k=1}^\infty V b_k \frac{z^k}{k!} \right) =
  \sum_{N=0}^\infty Z_N \frac{z^N}{N!},
  \label{eq:b}
\end{equation}
which enable us to write the equation of state in the form of an activity expansion of the pressure $p$,
\begin{equation}
  \beta p = \sum_{k=1}^\infty \frac{b_k}{k!} z^k.
  \label{eq:virial_z}
\end{equation}
Our $b_k$ are related to the cluster integrals $\bar{b}_k$ of Mayer and
Hill~\cite{Mayer40,Hill56} by $b_k = k!\,\bar{b}_k$.
The expression of $b_k$ as a function of $Z_N$ has been derived by Ursell~\cite{Ursell27} and is known
as the {\em exponential formula} in combinatorics~\cite{Stanley12},
\begin{equation}
  Z_{|S|} = \sum_{\pi \in {\cal S}(S)} \prod_{B \in \pi} V b_{|B|},
  \label{eq:Z_of_b}
\end{equation}
where we have denoted with $S$ a general set of numbers, with $|S|$ the number of elements of $S$,
and with ${\cal S}(S)$ the set of the splittings of $S$, that is, the set of all non-empty, pairwise
disjoint subsets of $S$ whose union is $S$. The 
inverse of Eq.~(\ref{eq:Z_of_b}) is
\begin{equation}
  V b_{|S|} = \sum_{\pi \in {\cal S}(S)} (-1)^{|\pi|-1} (|\pi|-1)! \prod_{B \in \pi} Z_{|B|}.
  \label{eq:b_of_Z}
\end{equation}
A sketch of the proof of Eqs.~(\ref{eq:Z_of_b}) and (\ref{eq:b_of_Z}) is shown in
Appendix~\ref{app:a}.

There are several important properties of the cluster functions that will be useful in the
following. First of all, they are functions of temperature $T$ only. Second, they represent the {\em
  connected} part of the partition functions $Z_N$, meaning that they are obtained by integrating
functions that are zero for those configurations where at least one particle is far from the others.
Third, the integrand of $b_k$ depends on the coordinates of $k$ molecules. Each
molecule $i$ is described by the position $\mbr_i$ of a reference point and by internal
coordinates $\xi_i$, which include its orientation and conformation and, in the path-integral
representation of Sec.~\ref{sec:pimc}, the shape of its ring polymer. With these variables,
\begin{equation}
  Z_k = \int \dd\mu_1 \cdots \dd\mu_k \, W_k(1,\dots,k), \qquad
  \dd\mu_i = \dd\mbr_i \, P_1(\xi_i) \, \dd\xi_i,
  \label{eq:Zk_int}
\end{equation}
where $P_1(\xi)$ is the normalized distribution of the internal coordinates of an isolated
molecule and $W_k$ is the Boltzmann factor of $k$ molecules, with $W_1 = 1$ so that $Z_1 = V$.
Since a product of the $Z_{|B|}$ in Eq.~(\ref{eq:b_of_Z}) is the integral of the product of the
corresponding Boltzmann factors over disjoint groups of molecules, the same relation holds between
the integrands, and
\begin{equation}
  b_k = \frac{1}{V} \int \dd\mu_1 \cdots \dd\mu_k \, \tilde{b}_k(1,\dots,k), \qquad
  \tilde{b}_S = \sum_{\pi \in {\cal S}(S)} (-1)^{|\pi|-1} (|\pi|-1)! \prod_{B \in \pi} W_B,
  \label{eq:bt}
\end{equation}
where $W_B$ is the Boltzmann factor of the molecules in $B$ and $\tilde{b}_k \equiv
\tilde{b}_{\{1,\dots,k\}}$. In the terminology of Ref.~\cite{Wheatley20}, $\tilde{b}_S$ is the
Ursell function of the molecules in $S$. The cluster function $b_k$ is therefore an integral over $k$
molecules, each with its own $\mbr_i$ and $\xi_i$, of a function $\tilde{b}_k$ that vanishes
whenever a group of molecules is far from the others. Translational invariance implies that the
integral is proportional to the volume $V$, which is why the factor $1/V$ appears explicitly in
the definition of $b_k$ in Eq.~(\ref{eq:bt}), making $b_k$ independent of $V$.

Computed from Eq.~(\ref{eq:bt}), however, $\tilde{b}_S$ is a difference of Boltzmann factors of
order one also when one molecule is far from the others. In floating point arithmetic, this leads to
a serious loss of significant digits. This is avoided by the usual expansion in Mayer
functions~\cite{Mayer40,Hill56}. Writing the interaction energy of a group of molecules as a sum
of many-body contributions $\phi_T$ over its subsets $T$ with $|T|\geq 2$, one has
\begin{equation}
  W_S = \prod_{T \subseteq S,\, |T| \geq 2} (1 + f_T), \qquad
  f_T = \ee^{-\beta\phi_T} - 1,
  \label{eq:W_f}
\end{equation}
and $\tilde{b}_S$ is the sum of the connected Mayer graphs on $S$, in which each many-body
function $f_T$ is a bond joining all the molecules of $T$,
\begin{equation}
  \tilde{b}_S = \sum_{\text{$H$ connected on $S$}} \ \prod_{T \in H} f_T ,
  \label{eq:bt_connected}
\end{equation}
where $H$ runs over the sets of subsets $T$ that connect all the molecules of $S$.
Each term of Eq.~(\ref{eq:bt_connected}) contains a Mayer function reaching every molecule.

\subsection{The virial expansion}
\label{sec:virial}

The usual virial expansion of the pressure as a function of the density $\rho$,
\begin{equation}
  \beta p = \sum_{n=1}^\infty B_n \rho^n,
  \label{eq:virial}
\end{equation}
can be obtained from Eq.~(\ref{eq:virial_z}) using the result
\begin{equation}
  \rho = \frac{\langle N \rangle}{V} = \frac{z}{V} \frac{\partial \ln \Xi}{\partial z}
  = \sum_{n=0}^\infty \frac{b_{n+1}}{n!} z^{n+1},
  \label{eq:rho}
\end{equation}
by inverting this series term by term and substituting in Eq.~(\ref{eq:virial_z}). In this way, one
obtains an expression for $B_n$ as a function of the cluster functions $b_k$.  The most direct
method to achieve this result uses the Lagrange inversion theorem to compute $z(\rho)$, but we derive $B_n(b_k)$ in
Appendix~\ref{app:Bn} using a shortcut from complex analysis~\cite{Whittaker}. The result is
\begin{equation}
\begin{gathered}
B_n=-\frac{n-1}{n!}\sum_{\{ m_k \}}(-1)^{m-1}\,\Omega_n(\{m_k\})\prod_{k=1}^{n-1}b_{k+1}^{m_k},\\
\Omega_n(\{m_k\})=\frac{(n+m-2)!}{\prod_{k=1}^{n-1} m_k!\,(k!)^{m_k}} ,
\end{gathered}
\label{eq:Bn}
\end{equation}
where $\{ m_k \}$ is any set of non-negative integers satisfying
\begin{equation}
  \sum_{k=1}^{n-1} k\,m_k = n-1, \qquad
  \sum_{k=1}^{n-1} m_k = m.
  \label{eq:constraint}
\end{equation}
For $n=2$, the only set is $m_1=1$; for $n=3$ the sets are $\{m_1=2\}$ and $\{m_2=1\}$; for $n=4$
they are $\{m_3=1\}$, $\{m_1=1,m_2=1\}$ and $\{m_1=3\}$. Equation~(\ref{eq:Bn}) then gives
\begin{equation}
  B_2 = -\frac{b_2}{2}, \qquad
  B_3 = b_2^2 - \frac{b_3}{3}, \qquad
  B_4 = -\frac{b_4}{8} + \frac{3}{2} b_3 b_2 - \frac{5}{2} b_2^3 .
  \label{eq:B234}
\end{equation}
These are the well-known results $B_2 = -\bar{b}_2$, $B_3 =
4\bar{b}_2^2 - 2\bar{b}_3$ and $B_4 = -20\bar{b}_2^3 + 18\bar{b}_2\bar{b}_3 -
3\bar{b}_4$~\cite{Mayer40,Hill56}.

\begin{figure}[htb]
\centering
\begin{tikzpicture}[scale=1.0]
  \begin{scope}[shift={(0,0)}]
    \sqc \HQ{p1}{p2}{p3}{p4} \sqv
    \node[font=\small,align=center] at (0.5,-0.85) {$b_4$: single\\ 1 diagram\\ weight 1};
  \end{scope}
  \begin{scope}[shift={(3.6,0)}]
    \sqc \HT{p1}{p2}{p3} \HE{p1}{p4} \sqv
    \node[font=\small,align=center] at (0.5,-0.85) {$b_3b_2$: triplet + pair\\ 12 diagrams\\ weight 1};
  \end{scope}
  \begin{scope}[shift={(7.2,0)}]
    \sqc \HE{p1}{p2} \HE{p1}{p3} \HE{p1}{p4} \sqv
    \node[font=\small,align=center] at (0.5,-0.85) {$b_2^3$: star\\ 4 diagrams\\ weight $2!=2$};
  \end{scope}
  \begin{scope}[shift={(10.8,0)}]
    \sqc \HE{p1}{p2} \HE{p2}{p3} \HE{p3}{p4} \sqv
    \node[font=\small,align=center] at (0.5,-0.85) {$b_2^3$: path\\ 12 diagrams\\ weight $1!\,1!=1$};
  \end{scope}
\end{tikzpicture}
\caption{The hypertrees on four particles, one of each shape: a pair is drawn as a line, a larger
  cluster as a filled polygon. Under each shape: the monomial it represents, the number of labeled
  diagrams, and the weight $\prod_{v=1}^n(\deg_v-1)!$.}
\label{fig:B4}
\end{figure}
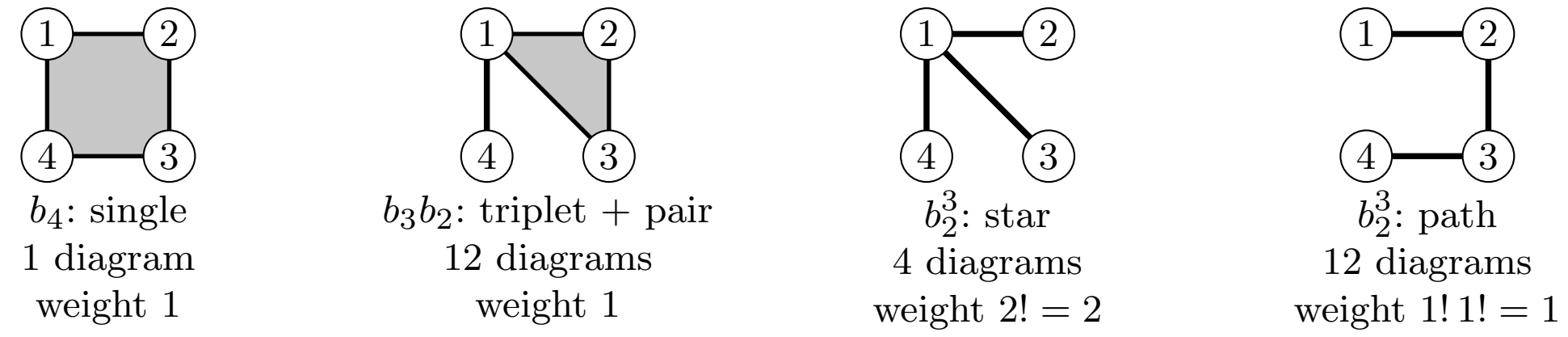

Each addend of Eq.~(\ref{eq:Bn}), {\em i.e.}, each set $\{m_k\}$, can be represented pictorially by graphs
made of $m$ polygons (segments for pairs), also called hyperedges: $m_k$ of them have $k+1$
vertices, and every one represents one of the cluster functions $b_{k+1}$ in the product.  The graph is
built by attaching the hyperedges one at a time, each at exactly one vertex of those already placed,
so that no loops are formed, as a consequence of the constraints in Eq.~(\ref{eq:constraint}).
Every hyperedge with $k+1$ vertices then adds $k$ new ones, and the
constraint (\ref{eq:constraint}) ensures that the final graph has exactly $n$ vertices, labeled
$1,\dots,n$. Graphs built in this way are called {\em hypertrees}, and the vertices where different
hyperedges meet are called {\em hinges}. Notice that the same set of $\{m_k\}$ can be
shared by hypertrees of different topology. This first happens for $n=4$ and results in the star and
path hypertrees depicted in Fig.~\ref{fig:B4}, both corresponding to $m_1 = 3$ and all other $m_k
=0$.
The coefficient $\Omega_n(\{m_k\})$ in Eq.~(\ref{eq:Bn}) counts all the possible labeled
hypertrees with given $\{ m_k \}$, each given a specific weight that depends only on how many
hyperedges meet at each vertex according to 
\begin{equation}
  w({\cal T}) = \prod_{v=1}^n (\mathrm{deg}_v - 1)!,
  \label{eq:hypertree_w}
\end{equation}
where $\mathrm{deg}_v$ is the degree of vertex $v$, that is, the number of hyperedges meeting at vertex
$v$ in the hypertree $\cal T$.

Equation~(\ref{eq:hypertree_w}) was verified by Hellmann and Bich up to $n=8$ and
conjectured to hold in general. It had in fact been derived in 1965 by Sherman~\cite{Sherman65} and
by Stell~\cite{Stell65} in the context of the cluster--star inversion problem of statistical mechanics, as also noted by
Wheatley and coworkers~\cite{Wheatley20}.
A short proof, based on a classical result on the enumeration of trees~\cite{Moon70}, is given in
Appendix~\ref{app:weights}. Replacing $\Omega_n(\{m_k\})$ in Eq.~(\ref{eq:Bn}) by the sum of the weights of
the corresponding hypertrees, as proven in Eq.~(\ref{eq:claim}), $B_n$ becomes a single sum over hypertrees:
\begin{equation}
B_n=-\frac{n-1}{n!}\sum_{{\cal T}\ \text{on}\ \{1,\dots,n\}} (-1)^{|{\cal T}|-1} w({\cal T})\prod_{e\in {\cal T}}b_{|e|},
\label{eq:B_hypertree}
\end{equation}
where $\cal T$ runs over the hypertrees on $n$ particles, $e$ over the hyperedges of $\cal T$, $|e|$ is the
number of particles in $e$, and $w(\cal T)$ is given by Eq.~(\ref{eq:hypertree_w}). For notational
convenience, we have defined $|\cal T|$ as the number of hyperedges of hypertree $\cal T$: this is
the same quantity as $m$ in Eqs.~(\ref{eq:Bn}) and  (\ref{eq:constraint}).

\subsection{Path-integral generalization}
\label{sec:pimc}

One possible implementation of Eq.~(\ref{eq:B_hypertree}) would be to compute all the cluster
functions $b_k$ and then collect the values to get $B_n$. Unfortunately, as discussed by Hellmann
and Bich~\cite{Hellmann11}, this approach suffers from catastrophic cancellation: the values
of $b_k$ generally increase as a function of $k$, while $B_n$ is given by sums of products of $b_k$
with alternating signs, resulting in huge cancellation errors in floating point arithmetic, since
$b_k$ are much larger than the $B_n$ they combine into.
However, each of the addends of Eq.~(\ref{eq:B_hypertree}) can be written as an integral of functions of
$n$ particles: when the sum is evaluated at the level of the {\em integrand}, the hypertree structure
enables rewriting the integrand in a way that avoids catastrophic cancellation.

In order to sum the terms of Eq.~(\ref{eq:B_hypertree}) at the level of the integrand, each
product $\prod_{e\in{\cal T}} b_{|e|}$ must be written as an integral over the {\em same} $n$
molecules. Using Eq.~(\ref{eq:bt}) for each factor, the product is an integral over
$\sum_{e\in{\cal T}}|e| = n - 1 + |{\cal T}|$ sets of coordinates, since a hinge $v$ belongs to
$\mathrm{deg}_v$ hyperedges and has a separate set of coordinates $(\mbr_v,\xi_v)$ in each of
them. Consider the simplest case, the hypertree $\{1,2\},\{1,3\}$ of $B_3$, which represents
$b_2^2$, and define
\begin{equation}
  g(\xi_1) = \int \dd\mu_2 \, \tilde{b}_{12},
\end{equation}
which does not depend on $\mbr_1$ because of translational invariance, so that $b_2 = \langle g
\rangle$, the average over $P_1(\xi_1)$. Then
\begin{equation}
  b_2^2 = \langle g \rangle^2, \qquad \text{whereas} \qquad
  \frac{1}{V}\int \dd\mu_1 \dd\mu_2 \dd\mu_3 \, \tilde{b}_{12} \tilde{b}_{13} = \langle g^2 \rangle .
\end{equation}
The integral over three molecules, in which molecule 1 has a single set of coordinates, gives
$b_2^2$ only if $g$ does not depend on $\xi_1$. In general,
\begin{equation}
  \prod_{e\in{\cal T}} b_{|e|} = \frac{1}{V} \int \dd\mu_1 \cdots \dd\mu_n \prod_{e\in{\cal T}}
  \tilde{b}_e
  \label{eq:hinge}
\end{equation}
holds if the integral of each branch of the hypertree does not depend on the coordinates of the
hinge to which it is attached, a property that we call {\em hinge factorization}. The dependence
on the position of the hinge is removed by translation invariance and that on its orientation by
rotational invariance, so that hinge factorization holds for atoms and rigid molecules: in this case
all the terms of Eq.~(\ref{eq:B_hypertree}) are integrals over the same variables, as in the
approach of Hellmann and Bich~\cite{Hellmann11}. The resulting integrand, $\sum_{\cal T}
(-1)^{|{\cal T}|-1} w({\cal T}) \prod_{e\in{\cal T}} \tilde{b}_e$, is known as the Husimi
function~\cite{Husimi50,Wheatley20}.

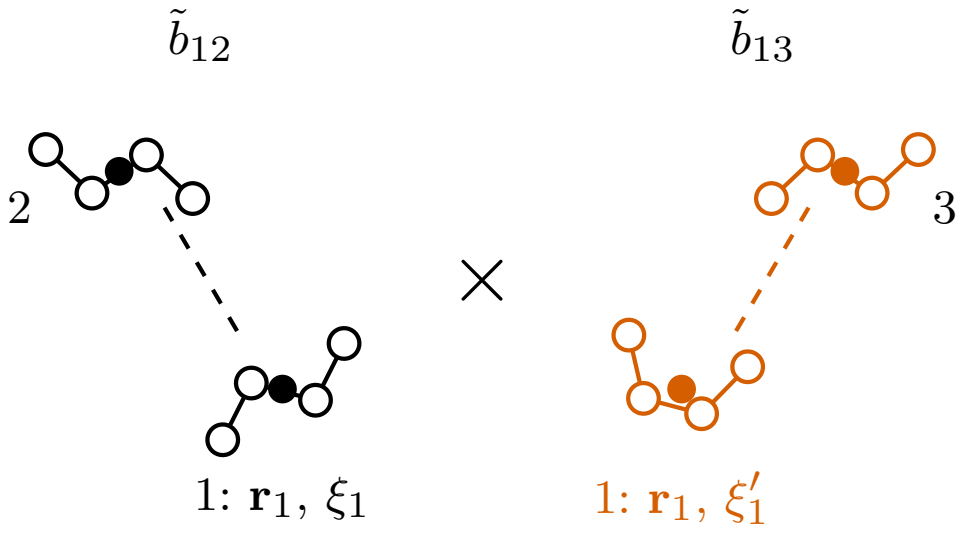
\begin{figure}[htb]
\centering
\begin{tikzpicture}[scale=1.2]
    \node[font=\small] at (0.45,2.25) {$\tilde{b}_{12}$};
    \chain{famA}{(0.0,1.5)}{0}{(-0.27,0.08) (-0.1,-0.08) (0.1,0.06) (0.27,-0.1)}
    \node[font=\scriptsize] at (-0.55,1.3) {$2$};
    \chain{famA}{(0.9,0.3)}{20}{(-0.27,-0.1) (-0.1,0.06) (0.1,-0.08) (0.27,0.08)}
    \node[font=\scriptsize,famA] at (0.9,-0.3) {$1$: $\mbr_1$, $\xi_1$};
    \draw[dashed,famA,thick] (0.65,0.62) -- (0.25,1.3);
    \node[font=\Large] at (2.0,0.9) {$\times$};
    \node[font=\small] at (3.55,2.25) {$\tilde{b}_{13}$};
    \chain{famC}{(3.1,0.3)}{-20}{(-0.25,0.12) (-0.12,-0.08) (0.1,-0.06) (0.2,0.16)}
    \node[font=\scriptsize,famC] at (3.1,-0.3) {$1$: $\mbr_1$, $\xi'_1$};
    \chain{famC}{(4.0,1.5)}{0}{(-0.27,-0.1) (-0.1,0.06) (0.1,-0.08) (0.27,0.08)}
    \node[font=\scriptsize] at (4.55,1.3) {$3$};
    \draw[dashed,famC,thick] (3.4,0.62) -- (3.8,1.3);
\end{tikzpicture}
\caption{The integrand of Eq.~(\ref{eq:cherry}) for the hypertree
    $\{1,2\},\{1,3\}$ of flexible chain molecules (the filled dots are the reference points). The
    hinge molecule 1 appears in both factors at the same position $\mbr_1$, but with two
    independent conformations: $\xi_1$ (black) in $\tilde{b}_{12}$ and $\xi'_1$ (vermilion) in
    $\tilde{b}_{13}$.}
\label{fig:cherry}
\end{figure}

However, hinge factorization fails when the hinge has internal degrees of freedom, as for flexible
molecules, because the integral of a branch depends on the conformation of the hinge molecule. In
this case, the product $b_2^2$ can be reproduced exactly if molecule 1 has a single position
$\mbr_1$ but two independent sets of internal coordinates, $\xi_1$ in $\tilde{b}_{12}$ and $\xi'_1$
in $\tilde{b}_{13}$, as shown in Fig.~\ref{fig:cherry}:
\begin{equation}
  b_2^2 = \frac{1}{V} \int \dd\mbr_1 \, P_1(\xi_1) \dd\xi_1 \, P_1(\xi'_1) \dd\xi'_1 \,
  \dd\mu_2 \dd\mu_3 \, \tilde{b}_{12}(\mbr_1,\xi_1;2) \, \tilde{b}_{13}(\mbr_1,\xi'_1;3).
  \label{eq:cherry}
\end{equation}
The failure of the hinge factorization for flexible molecules was first noticed by Caracciolo,
Mognetti, and Pelissetto for polymers~\cite{Caracciolo06,Caracciolo08}, and by Shaul, Schultz, and
Kofke, who called the resulting additional terms ``uniquely flexible'' contributions, computed them up to
$B_5$ for classical molecular models~\cite{Shaul11}, and developed a path-integral formulation up to
$B_4$~\cite{Shaul12}.

Similarly to the case of classical flexible molecules, hinge factorization fails in the
path-integral formulation of $B_n$ with Boltzmann
statistics~\cite{Garberoglio09,Garberoglio11,Garberoglio21,Review2023}, where each quantum particle
is represented by a ring polymer of $P$ beads, and the partition function takes the form of
Eq.~(\ref{eq:Zk_int}): $\mbr_i$ is the position of one bead (or of the centroid) of ring $i$,
$\xi_i$ is the shape of the ring, $P_1$ is the distribution of the shapes of a free ring polymer,
and $W_k$ is the Boltzmann factor of the interaction energy averaged over the $P$ imaginary-time
slices [so that $\phi_T$ in Eq.~(\ref{eq:W_f}) is replaced by its average over the slices]. 

\begin{figure}[htb]
\centering
\begin{tikzpicture}[scale=1.05]
  \begin{scope}[shift={(0,0)}]
    \sqc \HQ{p1}{p2}{p3}{p4} \sqv
    \node[font=\small,align=center] at (0.5,-0.6) {single\\$\chi_{\cal T}(3)=3$};
  \end{scope}
  \begin{scope}[shift={(3.0,0)}]
    \sqc \HT[famB]{p1}{p2}{p3} \HE[famC]{p1}{p4} \sqv
    \node[font=\small,align=center] at (0.5,-0.6) {triplet + pair\\$\chi_{\cal T}(3)=6$};
  \end{scope}
  \begin{scope}[shift={(6.0,0)}]
    \sqc \HE[famA]{p1}{p2} \HE[famB]{p1}{p3} \HE[famC]{p1}{p4} \sqv
    \node[font=\small,align=center] at (0.5,-0.6) {star\\$\chi_{\cal T}(3)=6$};
  \end{scope}
  \begin{scope}[shift={(9.0,0)}]
    \sqc \HE[famA]{p1}{p2} \HE[famC]{p2}{p3} \HE[famA]{p3}{p4} \sqv
    \node[font=\small,align=center] at (0.5,-0.6) {path\\$\chi_{\cal T}(3)=12$};
  \end{scope}
\end{tikzpicture}
\caption{One proper coloring of each hypertree of Fig.~\ref{fig:B4} with
    families 1 (black), 2 (green) and 3 (vermilion), and the number $\chi_{\cal T}(3)$ of proper
    colorings of each. Hyperedges sharing a molecule have different colors; in the path, the two
    end pairs [(1,2) and (3,4)] share no molecule and may have the same color.}
\label{fig:B4_colored}
\end{figure}
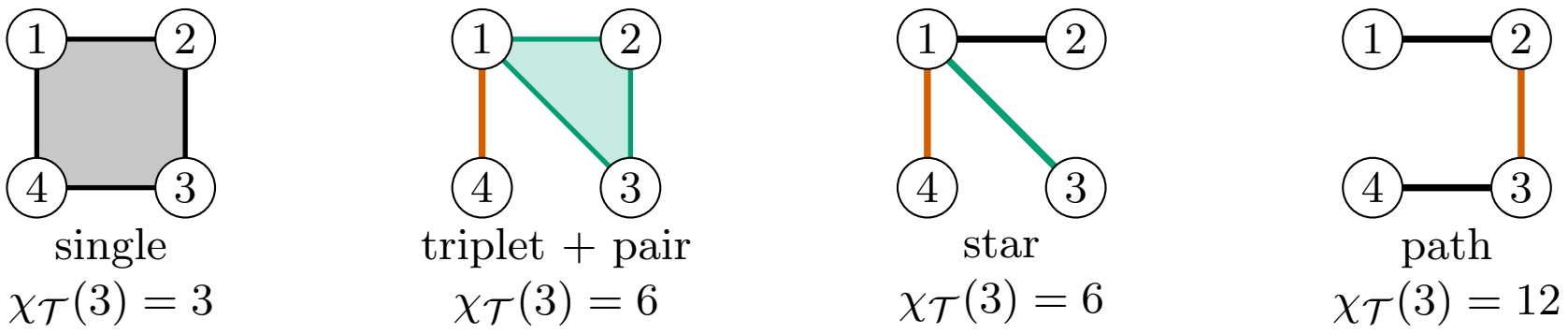

Equation~(\ref{eq:cherry}) and Fig.~\ref{fig:cherry} show how to write $B_n$ as a single integral also when the hinges do
not factorize, as for flexible molecules and quantum particles with Boltzmann statistics: in each hypertree, the hyperedges
meeting at a hinge must use independent internal coordinates of the hinge molecule, while the
molecules within a hyperedge have a single set of coordinates, since $\tilde{b}_e$ represents one
cluster function. This is equivalent to a {\em proper coloring} of the hyperedges, in which
hyperedges sharing a molecule have different colors. Colorings are most easily implemented using
{\em families}~\cite{Garberoglio11,Garberoglio21}: at each configuration of the reference
positions $\mbr_1,\dots,\mbr_n$, $N_f$ independent sets of internal coordinates
$\xi_i^{(\alpha)}$, $\alpha = 1,\dots,N_f$, are drawn for all the molecules, and the cluster
functions $\tilde{b}_e^{(\alpha)}$ are computed in each family. A hypertree with coloring $c$
contributes $\prod_{e\in{\cal T}} \tilde{b}_e^{(c(e))}$, which integrates to $\prod_{e\in{\cal T}}
b_{|e|}$ because each set of internal coordinates appears in one factor at most. Averaging over
all the proper colorings of each hypertree gives
\begin{equation}
  B_n = -\frac{n-1}{n!\,V} \int \dd\mbr_1 \cdots \dd\mbr_n \left\langle \sum_{\cal T}
  (-1)^{|{\cal T}|-1} \frac{w({\cal T})}{\chi_{\cal T}(N_f)} \sum_{c\ \mathrm{proper}}
  \prod_{e\in{\cal T}} \tilde{b}_e^{(c(e))} \right\rangle ,
  \label{eq:Bn_families}
\end{equation}
where $\langle\cdots\rangle$ is the average over the internal coordinates of the $N_f$ families and
$\chi_{\cal T}(N_f)$ is the number of proper colorings of $\cal T$ with $N_f$ colors. Examples for
$n=4$ are shown in Fig.~\ref{fig:B4_colored}. Since at most $n-1$ hyperedges meet at a molecule
(in the star), $N_f = n-1$ families are necessary and sufficient for all the hypertrees. For
classical atoms, all the families coincide, and Eq.~(\ref{eq:Bn_families}) reduces to the
Hellmann--Bich integrand.

\subsubsection{Numerical implementation}
\label{sec:implementation}

The integrand of Eq.~(\ref{eq:Bn_families}) is evaluated as follows.

{\em Families and cluster functions.} At each Monte Carlo point, $N_f = n-1$ independent sets of
internal coordinates (ring-polymer shapes) are drawn from $P_1$ for all the molecules, at common
reference positions. The cluster functions $\tilde{b}_S^{(\alpha)}$ for all the subsets $S$ of
molecules and all the families $\alpha$ are computed once and shared by all the hypertrees. They
are obtained from Eq.~(\ref{eq:bt_connected}) by a step-by-step accumulation over the set partitions of
$S$: the Mayer functions $f_T$ (pair, three-body, and four-body) are added one at a time, keeping,
for every partition of $S$, the summed weight of the sets of bonds whose connected components are
the blocks of that partition; $\tilde{b}_S^{(\alpha)}$ is the weight of the partition with a
single block (strongly bound subsets are discussed below).

{\em Hypertrees and colorings.} The labeled hypertrees on $n$ molecules number 1, 4, 29, 311,
4447, 79745, and 1722681 for $n=2,\dots,8$, corresponding to 1, 2, 4, 9, 22, 59, and 165 different
topologies~\cite{Hellmann11}. Coloring the hyperedges one at a time, starting from any of them,
gives $N_f$ choices for the first one and $(N_f-1)(N_f-2)\cdots(N_f-\mathrm{deg}_v+1)$ choices
for the other hyperedges meeting at each hinge $v$; since there are no loops, no other
constraint arises, and
\begin{equation}
  \chi_{\cal T}(N_f) = N_f \prod_{v=1}^n \frac{(N_f-1)!}{(N_f-\mathrm{deg}_v)!} .
  \label{eq:PT}
\end{equation}
With $N_f = n-1$, the total number of colored hypertrees is $(n-1)^{2n-3}$: 243 for $B_4$, but
about $10^{11}$ for $B_8$, so that the colorings cannot be enumerated explicitly at high orders.

{\em Recursion over subsets.} The sum over hypertrees and colorings in
Eq.~(\ref{eq:Bn_families}) is evaluated by a recursion over subsets of molecules, in which the
hypertrees are never listed. By Eqs.~(\ref{eq:hypertree_w}) and (\ref{eq:PT}), the weight of a
colored hypertree factorizes over the molecules,
\begin{equation}
  \frac{w({\cal T})}{\chi_{\cal T}(N_f)} = \frac{1}{N_f} \prod_{v=1}^n \phi(\mathrm{deg}_v),
  \qquad \phi(d) = \binom{N_f-1}{d-1}^{-1},
  \label{eq:phi}
\end{equation}
and $(-1)^{|{\cal T}|-1} \prod_{e\in{\cal T}} \tilde{b}_e = -\prod_{e\in{\cal T}}(-\tilde{b}_e)$.
Taking molecule 1 as the root, every hypertree is a collection of branches hanging from it, and
every branch is made of a hyperedge with smaller branches hanging from its other molecules. For a
molecule $u$, a set $X$ of molecules not containing $u$ and 1, and a set $C$ of families, let
$A_u(X,C)$ be the weighted sum of all the colored branches hanging from $u$ that contain exactly
the molecules of $X$ and whose hyperedges containing $u$ have the families in $C$, one each.
Removing the hyperedge with the largest family $\gamma = \max C$, so that every colored
hypertree is generated exactly once, gives
\begin{equation}
\begin{gathered}
  A_u(X,C) = \sum_{\emptyset \neq B \subseteq X} E_u(B,\gamma)\,
  A_u(X\setminus B, C\setminus\{\gamma\}), \qquad A_u(\emptyset,C) = \delta_{C,\emptyset}, \\
  E_u(B,\alpha) = -\sum_{\emptyset \neq Y \subseteq B} \tilde{b}^{(\alpha)}_{Y\cup\{u\}}
  \sum_{\{Z_y\}} \prod_{y\in Y} \hat{A}_y(Z_y,\alpha), \\
  \hat{A}_y(Z,\alpha) = \sum_{C \not\ni \alpha} \phi(|C|+1)\, A_y(Z,C).
\end{gathered}
\label{eq:subset_recursion}
\end{equation}
Here $E_u(B,\alpha)$ represents a single hyperedge of family $\alpha$, made of $u$ and the
molecules $Y$, with the remaining molecules $B\setminus Y$ distributed in all possible ways into
disjoint, possibly empty, sets $Z_y$ hanging from the molecules $y \in Y$. The quantity
$\hat{A}_y(Z,\alpha)$ is what such a hyperedge sees below $y$: the hyperedges hanging from $y$
must have families different from $\alpha$, and $y$ has degree $|C|+1$. The sum over the
$\{Z_y\}$ is computed by an auxiliary recursion that adds the molecules of $Y$ one at a time.
Processing the sets by increasing size, Eq.~(\ref{eq:Bn_families}) becomes
\begin{equation}
  B_n = \frac{n-1}{n!\,N_f\,V} \int \dd\mbr_1 \cdots \dd\mbr_n \left\langle
  \sum_{C \neq \emptyset} \phi(|C|)\, A_1(\{2,\dots,n\},C) \right\rangle .
  \label{eq:Bn_subset}
\end{equation}
The cost of the recursion scales as $n\,2^{N_f}\,3^{n-1}$, about $2\times10^6$ operations per
configuration for $B_8$, compared with up to $\sim 10^9$ for an explicit
hypertree-by-hypertree evaluation, and also makes $B_9$ and $B_{10}$ accessible in principleE For
classical atoms, where all the families coincide, an analogous recursion without families, with
the weights $(\mathrm{deg}_v-1)!$ of Eq.~(\ref{eq:hypertree_w}), evaluates the Husimi function
without enumerating the hypertrees, similarly in spirit to the recursion of
Ref.~\cite{Wheatley20}.

{\em Numerical stability.} Three features of the method keep the round-off error under control.
First, the Mayer functions $f_T$, see Eq.~(\ref{eq:W_f}), are computed with the {\tt expm1(x)} function of floating-point
libraries, which returns $\ee^x-1$ accurately even for $|x|\ll 1$, so that $f_T$ retains full
relative precision also when the molecules of $T$ are far apart.

Second, the cluster functions are evaluated as sums of connected Mayer graphs,
Eq.~(\ref{eq:bt_connected}), each containing a Mayer function that reaches every molecule: no
cancellation between terms of order one occurs, and the round-off error of $\tilde{b}_S$ is a
fraction $\sim 10^{-16}$ of the Mayer function of its most distant molecule. However, this is not
the case for strongly bound subsets, in which very large Mayer functions ({\em e.g.}, from
attractive three-body interactions) coexist with $f_T=-1$ from overlapping repulsive cores: the
products in Eq.~(\ref{eq:bt_connected}) then cancel to many digits, even though each $f_T$ is
accurate. For these subsets, we compute $\tilde{b}_S^{(\alpha)}$ also with the recursion of Wheatley
and coworkers~\cite{Wheatley20},
\begin{equation}
  \tilde{b}_S = W_S - \sum_{C:\ i \in C \subsetneq S} \tilde{b}_C \, W_{S\setminus C},
  \label{eq:wheatley_recursion}
\end{equation}
where $i$ is a fixed molecule of $S$,
and keep the value whose round-off estimate (the sum of the absolute values of the terms) is smaller.

Third, the recursion of Eq.~(\ref{eq:subset_recursion}) introduces no
cancellation beyond that already present in the integrand of Eq.~(\ref{eq:Bn_families}). Since
every hypertree connects all the $n$ molecules, the round-off error of the integrand decays with the
distance of the farthest molecule and gives a convergent contribution to the integral.

\section{Results}
\label{sec:results}

In this section, we present computational results of the approach outlined in Sec.~\ref{sec:method}
for neon and helium. In both the semiclassical and the PIMC calculations, the virial coefficients
have been computed with the Mayer-sampling Monte Carlo method~\cite{Singh04,Shaul12}.  Our PIMC
implementation is validated by comparison with the semiclassical approach implementing the
Hellmann--Bich formulation~\cite{Hellmann11} and used in
Refs.~\cite{Jaeger11_Ar,Hellmann17,ElHawary19,Hellmann22}, which we supplemented by a new code to
compute the quantum contribution from the three-body potential (which was previously assumed
classical) and the four-body potential.

In the case of neon, we present results up to $B_6$. In the case of helium, our values agree with
published semiclassical and PIMC results, with the exception of $B_6$, where we find a significant
deviation from literature data. Our calculations extend the virial series of helium up to $B_8$, with the latter only evaluated in
the semiclassical approximation. The effect of the latest four-body potentials is included in all the
values for neon and in $B_4$ and $B_5$ for helium, but not in $B_6$, $B_7$, and $B_8$ for helium.

The values reported in the tables below, together with the individual contributions to the virial
coefficients, are also available on Zenodo~\cite{Zenodo_Bn}. The dataset will be updated in the future
with additional temperatures and with results of higher precision.
In this work, we did not attempt to propagate the uncertainties from the potential to the
uncertainties of the virial coefficient. The quoted uncertainties are therefore just the statistical
uncertainties of the Monte Carlo calculations. In the following, two values are said to agree if
they differ by less than their combined expanded uncertainty with coverage factor $k=2$.

\subsection{Semiclassical simulations}
\label{sec:FH}

In the semiclassical approach, quantum effects are included to leading order in $\hbar^2$ by
replacing the interaction energy with a temperature-dependent effective potential, following
Feynman and Hibbs (FH)~\cite{FH65}. In this approach, the $k$-body nonadditive potential $V_k$ is replaced by
\begin{equation}
  V_k^{\rm FH}(\mbr_1,\dots,\mbr_k) = V_k(\mbr_1,\dots,\mbr_k) + \frac{\hbar^2\beta}{24M}
  \sum_{i=1}^k \nabla_i^2 V_k(\mbr_1,\dots,\mbr_k),
  \label{eq:VFH}
\end{equation}
which for the pair potential reduces to the familiar $V_2^{\rm FH}(r) = V_2(r) +
\hbar^2\beta\,[V_2''(r) + 2V_2'(r)/r]/(12M)$.
Since $V_k$ is translationally invariant, the term $M^{-1}\sum_{i=1}^k\nabla_i^2 V_k$ in
Eq.~(\ref{eq:VFH}) is evaluated as
$\sum_{j=1}^{k-1}\mu_j^{-1}\nabla^2_{\boldsymbol{\rho}_j} V_k$ along the $k-1$ Jacobi vectors
$\boldsymbol{\rho}_j$, with reduced masses $\mu_j$, using central finite differences, or
analytically from the B-spline representation when $V_3$ is interpolated. In configurations where
two particles are closer than the range where the potentials are reliable, the correction is set
to zero for $V_3$ and $V_4$, and the configuration is treated as a hard-core overlap for $V_2$.

In the semiclassical case we adopt the split:
\begin{equation}
\begin{split}
  B_n[V_2^{\rm FH},V_3^{\rm FH},V_4^{\rm FH}] = {}&
  \underbrace{B_n[V_2]}_{B_n^\mathrm{cl,2}} +
  \underbrace{B_n[V_2,V_3]-B_n[V_2]}_{\delta B_n^\mathrm{cl,3}} +
  \underbrace{B_n[V_2^{\rm FH}] - B_n[V_2]}_{\delta B_n^\mathrm{FH,2}} +\\
& \underbrace{
  \left( B_n[V_2^\mathrm{FH},V_3] - B_n[V_2^\mathrm{FH}]\right) -      
  \left( B_n[V_2,V_3]-B_n[V_2]\right)    
  }_{\delta B_n^\mathrm{FH,3cl}} + \\
    & \underbrace{
      B_n[V_2^\mathrm{FH},V_3^\mathrm{FH}] - B_n[V_2^\mathrm{FH}, V_3]
  }_{\delta B_n^\mathrm{FH,3qc}} + \\
  & \underbrace{ B_n[V_2^\mathrm{FH},V_3^\mathrm{FH}, V_4^\mathrm{FH}] -
      B_n[V_2^\mathrm{FH},V_3^\mathrm{FH}]}_{\delta B_n^\mathrm{FH,4}}
\end{split}
\label{eq:Bn_semi}
\end{equation}
where $B_n[\cdots]$ denotes the virial coefficient computed with the listed potentials.  In
particular, $B_n^\mathrm{cl,2}$ is the classical value of $B_n$ calculated with the pair potential
only, $\delta B_n^\mathrm{cl,3}$ is the classical contribution from the three-body potential,
$\delta B_n^\mathrm{FH,2}$ is the quantum correction due to the pair potential, $\delta
B_n^\mathrm{FH,3cl}$ is the quantum correction to the nonadditive contribution assuming that
only the pair potential is quantum-corrected, $\delta B_n^\mathrm{FH,3qc}$ is the nonadditive quantum
correction from the three-body potential and, finally, $\delta B_n^\mathrm{FH,4}$ is the
contribution of the four-body potential, computed with the Feynman--Hibbs potentials.  The first
four terms of Eq.~(\ref{eq:Bn_semi}) were obtained with the same code as in
Refs.~\cite{Jaeger11_Ar,Hellmann17,ElHawary19,Hellmann22}, and the remainder with a newly developed
code.

The semiclassical calculation is similar to that employed in previous works by Hellmann and
coworkers on seventh- and eighth-order virial equations of state, {\it e.g.},
Ref.~\cite{ElHawary19}. The first four components of Eq.~(\ref{eq:Bn_semi}) are computed using
vectorization of the Mayer-sampling integrand at multiple temperatures per run. A hard-sphere reference
system of diameter $3$ and $4$~\AA\ was used for He and Ne, respectively.

\subsection{Path-integral Monte Carlo simulations}

For the PIMC calculations, we found it convenient to evaluate $B_n$ using the following split:
\begin{equation}
  B_n = B_n^{(2)} + \Delta B_n^{(3-2)} + \Delta B_n^{(4-3)},
  \label{eq:Bn_split}
\end{equation}
where $B_n^{(2)}$ is the virial coefficient computed with the pair potential only, $\Delta
B_n^{(3-2)}$ is the contribution due to a non-zero three-body potential and $\Delta B_n^{(4-3)}$ is
the contribution due to a non-zero four-body potential~\cite{Shaul12,Schultz19,Garberoglio21,Wheatley23}.
Analogously to the semiclassical calculations, Mayer-sampling Monte Carlo was also used to compute the
various terms in Eq.~(\ref{eq:Bn_split}).

\subsection{Neon}
\label{sec:neon}

In the case of neon, we use the pair potential developed by Hellmann {\em et al.}~\cite{Hellmann21}
and the most recent three- and four-body potentials used in semiclassical and PIMC calculations up to
$B_4$~\cite{Hellmann26_Ne}. In the case of PIMC calculations, the number of beads was chosen
according to the expression $P = \mathrm{int}(4 + 800~\mathrm{K}/T)$,~\cite{Hellmann26}
where $\mathrm{int}(x)$ is the smallest integer larger than $x$.

\begin{table}[htb]
  \centering
  \caption{Fifth and sixth virial coefficients of neon, in
      cm$^{12}$\,mol$^{-4}$ and cm$^{15}$\,mol$^{-5}$, respectively, from the semiclassical
      FH approach of Sec.~\ref{sec:FH} and from PIMC,
      together with the standard statistical uncertainties $u$ from the Monte Carlo
      calculations. All values include the pair, three-body, and four-body
      contributions. Uncertainties do not include the uncertainties propagated from the potentials.}
  \label{tab:Ne_Bn}
  \footnotesize
  \setlength{\tabcolsep}{4pt}
  \setlength{\aboverulesep}{0pt}
  \setlength{\belowrulesep}{0pt}
  \renewcommand{\arraystretch}{1.15}
  \begin{tabular}{r|rrrr|rrrr}
    \toprule
    & \multicolumn{4}{c|}{$B_5$} & \multicolumn{4}{c}{$B_6$} \\
    $T$ (K) & FH & $u$(FH) & PIMC & $u$(PIMC) & FH & $u$(FH) & PIMC & $u$(PIMC) \\
    \midrule
    40 & $-$12448.3 & 288.8 & $-$24700.9 & 5701.8 & $-$11412312.3 & 67370.1 & $-$10499944.1 & 1319225.7 \\
    50 & $-$47546.2 & 61.6 & $-$48458.8 & 1432.3 & $-$2869177.9 & 9124.9 & $-$3280346.2 & 269275.6 \\
    60 & $-$43772.1 & 22.2 & $-$44208.2 & 467.8 & $-$527438.8 & 2474.5 & $-$405733.3 & 68294.2 \\
    70 & $-$13434.4 & 10.9 & $-$13125.2 & 231.5 & 543597.3 & 1011.2 & 567943.9 & 27059.6 \\
    80 & 9419.7 & 6.6 & 9372.0 & 126.6 & 838511.2 & 528.4 & 825646.0 & 13363.1 \\
    90 & 23354.1 & 4.5 & 23341.2 & 80.2 & 857366.4 & 321.6 & 851386.7 & 6452.5 \\
    100 & 31269.9 & 3.4 & 31310.9 & 59.5 & 794679.5 & 218.6 & 793353.1 & 3842.9 \\
    120 & 37580.6 & 2.3 & 37567.9 & 33.1 & 640907.3 & 124.0 & 642412.9 & 1744.6 \\
    140 & 38311.8 & 1.8 & 38269.9 & 21.5 & 518885.1 & 54.3 & 518145.8 & 995.8 \\
    160 & 37064.8 & 1.5 & 37063.2 & 13.1 & 429866.5 & 35.9 & 429587.8 & 571.5 \\
    180 & 35161.8 & 1.3 & 35149.6 & 13.1 & 363852.3 & 26.6 & 363146.6 & 386.8 \\
    200 & 33111.9 & 1.2 & 33115.8 & 9.7 & 313352.3 & 21.3 & 313397.3 & 279.8 \\
    220 & 31114.6 & 1.1 & 31105.0 & 7.8 & 273641.8 & 17.9 & 273669.7 & 194.0 \\
    240 & 29244.4 & 1.0 & 29234.6 & 6.2 & 241648.9 & 15.8 & 241585.0 & 152.3 \\
    260 & 27523.2 & 1.0 & 27513.9 & 5.2 & 215376.6 & 13.6 & 215285.9 & 132.7 \\
    273.16 & 26472.2 & 1.0 & 26468.9 & 4.7 & 200521.3 & 12.6 & 200380.5 & 113.6 \\
    300 & 24517.6 & 0.9 & 24501.2 & 3.9 & 174890.7 & 10.7 & 174713.2 & 90.4 \\
    400 & 19008.8 & 0.8 & 19002.9 & 2.5 & 113575.7 & 6.9 & 113580.6 & 51.0 \\
    500 & 15352.9 & 0.8 & 15350.5 & 1.8 & 80013.2 & 5.1 & 79980.8 & 29.9 \\
    750 & 10102.8 & 0.7 & 10100.6 & 1.0 & 40508.9 & 2.9 & 40466.1 & 15.0 \\
    1000 & 7343.2 & 0.6 & 7340.5 & 0.8 & 23916.0 & 2.1 & 23893.7 & 9.8 \\
    1500 & 4540.7 & 0.5 & 4539.7 & 0.4 & 10403.1 & 1.5 & 10410.7 & 4.7 \\
    2000 & 3154.6 & 0.4 & 3153.9 & 0.3 & 5210.3 & 1.4 & 5212.3 & 3.2 \\
    \botrule
  \end{tabular}
\end{table}

\begin{figure}[htb]
  \centering
  \includegraphics[width=\linewidth]{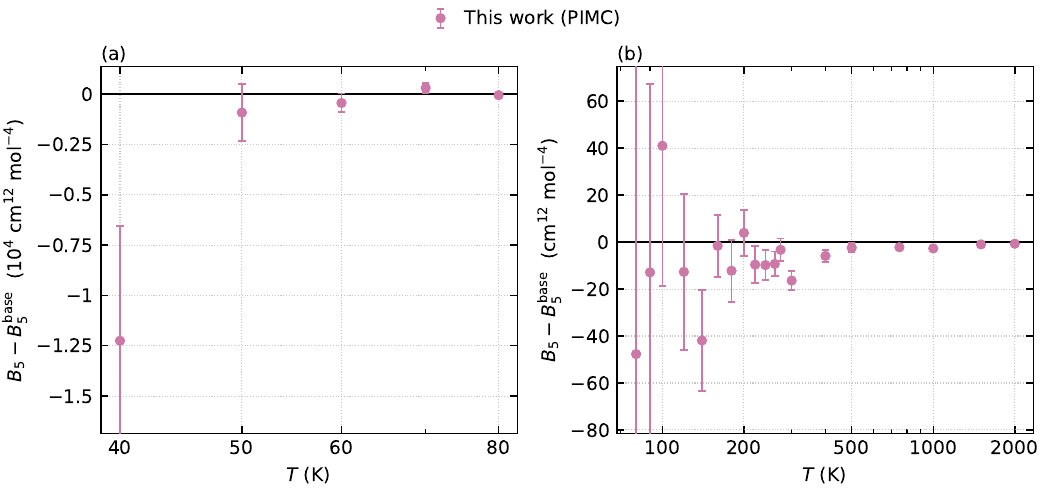}
  \includegraphics[width=\linewidth]{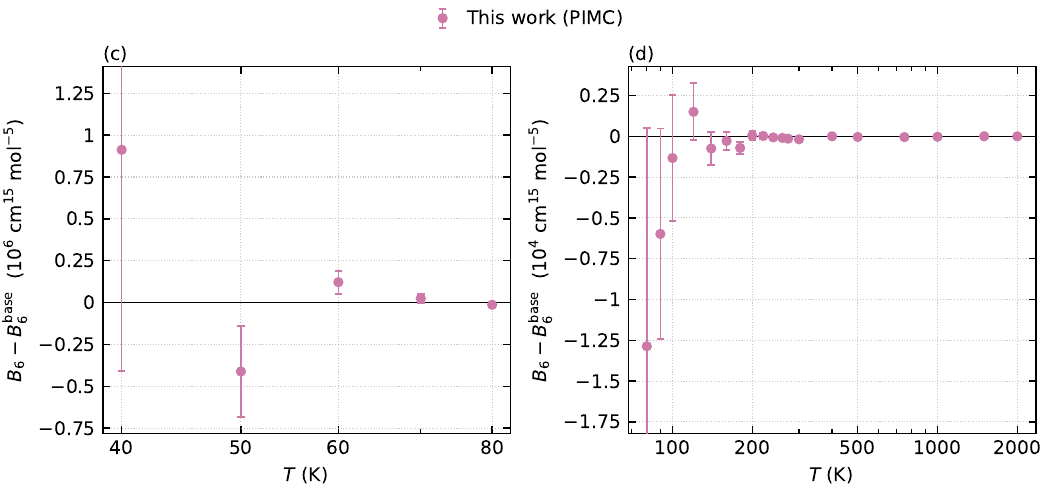}  
  \caption{$B_5$ (top) and $B_6$ (bottom) for natural neon from PIMC calculations, using as baseline the values obtained using
    the FH approach (see Table~\ref{tab:Ne_Bn}). The error bars represent the combined
    statistical uncertainties from the Monte Carlo calculations.}
  \label{fig:Ne_relative}
\end{figure}

Feynman--Hibbs and PIMC values of $B_5$ and $B_6$ for neon, computed assuming an average mass
$M = 20.1797$~u, are presented in Table~\ref{tab:Ne_Bn}. We report in
Fig.~\ref{fig:Ne_relative} the difference $B_n^\mathrm{PIMC} - B_n^\mathrm{FH}$; the error bars
represent the combined standard uncertainty $\sigma = \sqrt{u_\mathrm{PIMC}^2 + u_\mathrm{FH}^2}$.
The dataset of Ref.~\cite{Zenodo_Bn} reports the breakdown of $B_5$ and $B_6$ according to
Eq.~(\ref{eq:Bn_split}) for the PIMC case and Eq.~(\ref{eq:Bn_semi}) for the FH calculation.

Overall, the two sets of data are in good agreement: the differences exceed the combined expanded
uncertainty at only a few temperatures, the largest being $4.1\sigma$ for $B_5$ at 300~K. Above
120~K they are within about 0.1\% for $B_5$ and 0.2\% for $B_6$. This result supports the validity
of the implementation of the PIMC extension of the Hellmann--Bich approach
described in Sec.~\ref{sec:pimc}. 

In the semiclassical calculations, each contribution is computed directly as a difference. Apart
from points close to a change of sign, all contributions exceed their own uncertainty by at least an
order of magnitude, except for $B_6$ at the two lowest temperatures: the four-body contribution is not
resolved at 40~K, and the quantum and four-body contributions are only 4--7 times larger than their
uncertainties at 50~K. Compared with the uncertainty of the
total $B_n$, the three-body and pair quantum contributions are always dominant, and the four-body
contribution is significant at nearly all temperatures. The quantum correction to the three-body
potential is significant only for $B_5$ below about 300~K and is marginal for $B_6$.

The PIMC values have larger standard uncertainty than the semiclassical values, up to 20--30 times at
the lowest temperatures. Their uncertainty is dominated by the pair contribution. The terms of
Eq.~(\ref{eq:Bn_split}) are individually resolved, except for the three- and four-body contributions
to $B_6$ at 50~K, which are comparable to their uncertainties; the four-body contribution to $B_6$ at
40~K is only marginally resolved. Because of the large uncertainty of the pair contribution, the four-body contribution, typically about 0.1\% of
$B_n$, does not significantly change the total PIMC values below about 300~K. Where they can be
compared, the PIMC and semiclassical four-body contributions agree within the uncertainties.

\subsection{Helium}

In the case of helium, we used the latest pair~\cite{Czachorowski2020}, three-body~\cite{Lang23},
and four-body~\cite{Wheatley23} potentials and a relatively large number of beads per temperature,
$P = \mathrm{int}(6 + 3000~\mathrm{K}/T)$, following the comprehensive convergence study reported in
Ref.~\cite{Guo26}.  Unfortunately, the machine-learning nature of the four-body potential made it
significantly slower to compute than the pair and three-body potentials. The large number of
integrand evaluations needed to compute higher-order virial coefficients (of the order of billions)
prevented us from a complete evaluation of $\Delta B_n^{(4-3)}$, apart from $B_4$. In the case of $B_5$, we resorted to a
``semi-quantum'' approximation obtained by setting $P=4$. We could not apply this approximation to
$B_6$ except at the highest temperatures, where we obtained a roughly constant $\Delta B_6^{(4-3)} \sim 400 \pm
50$~cm${}^{15}$~mol${}^{-5}$.
Additionally, the four-body potential is defined in a piecewise and slightly discontinuous way. This
prevents a proper evaluation of the second derivatives needed for the Feynman--Hibbs contribution
$\delta B_n^\mathrm{FH,4}$ of Eq.~(\ref{eq:Bn_semi}). In this case, we used the PIMC values or the ``semi-quantum''
approximation, where available, to correct the semiclassical expression.

\begin{figure}[htb]
  \includegraphics[width=\linewidth]{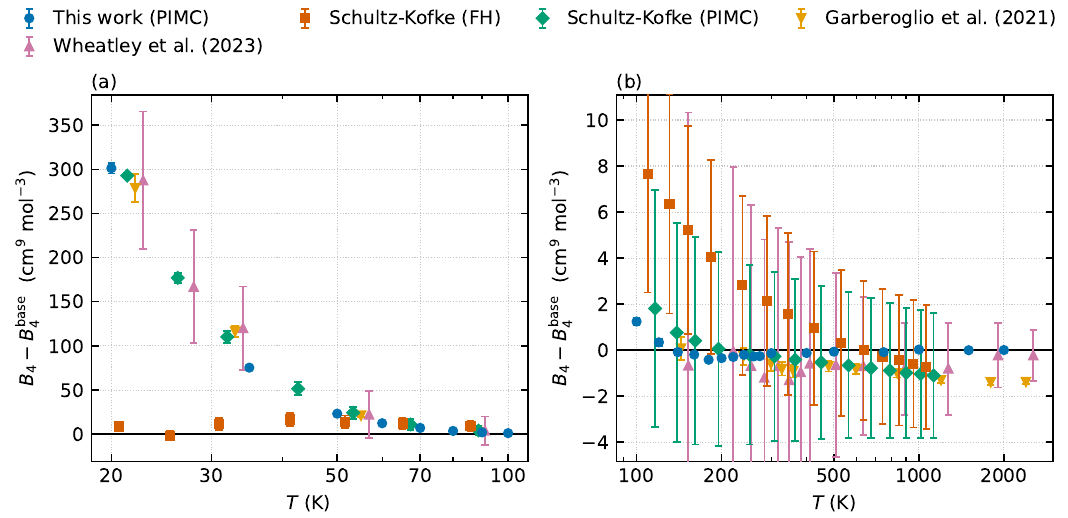}
  \caption{$B_4$ for ${}^4$He. The baseline is given by the values obtained in this work using the FH
    approach (see Table~\ref{tab:He_B4-B5}). Blue
    circles: PIMC values from this work. Vermilion squares: FH values from
    Ref.~\cite{Schultz19}. Green diamonds: PIMC values from Ref.~\cite{Schultz19}. Orange downward
    triangles: PIMC values from Ref.~\cite{Garberoglio21}. Rose-pink upward triangles: PIMC values from
    Ref.~\cite{Wheatley23}. Some datasets have been slightly shifted in temperature for the sake of
    readability. The error bars for Refs.~\cite{Schultz19} and \cite{Wheatley23} include the
    uncertainty propagated from the potentials; those for Ref.~\cite{Garberoglio21} are statistical
    only.}
  \label{fig:He_diff4}
\end{figure}

The results for $B_4$, shown in Table~\ref{tab:He_B4-B5} and reported in Fig.~\ref{fig:He_diff4},
confirm the validity of the numerical implementation. The PIMC values obtained with the current
approach and the FH results obtained with an independent implementation differ by at most 0.04\%
above 120~K. Some of these differences, mainly between 180 and 273~K, are statistically significant,
with the PIMC values slightly lower. At 120~K and below, the PIMC values are higher, increasingly so
as the temperature decreases, as expected when the thermal de~Broglie wavelength is large and the
effective interaction becomes more repulsive than its semiclassical approximation.

The values of $B_4$ computed here are also in very good agreement with those presented in
Refs.~\cite{Garberoglio21} and \cite{Wheatley23}. The latter values have been obtained with the
exact same potentials, up to the nonadditive four-body contribution, but with a completely independent
numerical implementation of the path-integral formulae.
We also notice a good agreement with the values reported in Ref.~\cite{Schultz19}, although these
values have been obtained using slightly different pair and three-body potentials.
The values of Refs.~\cite{Schultz19} and \cite{Garberoglio21} do not include the effect of the
four-body potential, and this results in a systematic shift, which is more apparent at high
temperatures. When the four-body contribution is removed from our values, the agreement with
Ref.~\cite{Garberoglio21} is within about two combined standard uncertainties at all common
temperatures.

\begin{table}[htb]
  \centering
  \caption{Fourth and fifth virial coefficients of ${}^4$He, in cm$^{9}$\,mol$^{-3}$ and
    cm$^{12}$\,mol$^{-4}$ respectively, from the semiclassical FH approach of Sec.~\ref{sec:FH} and from PIMC,
    together with the standard statistical uncertainties $u$ from the Monte Carlo calculations. All
    values include the pair, three-body, and four-body contributions. Uncertainties do not include
    the uncertainties propagated from the potentials.}
  \label{tab:He_B4-B5}
  \footnotesize
  \setlength{\tabcolsep}{4pt}
  \setlength{\aboverulesep}{0pt}
  \setlength{\belowrulesep}{0pt}
  \renewcommand{\arraystretch}{1.15}
  \begin{tabular}{r|rrrr|rrrr}
    \toprule
    & \multicolumn{4}{c|}{$B_4$} & \multicolumn{4}{c}{$B_5$} \\
    $T$ (K) & FH & $u$(FH) & PIMC & $u$(PIMC) & FH & $u$(FH) & PIMC & $u$(PIMC) \\
    \midrule
20  &   2489.562    &   0.133   &   2790.769    &   6.024   &   35309.2 &   15.6    &   43805.2 &   753.8   \\
35  &   2489.770    &   0.037   &   2565.131    &   1.711   &   34557.8 &   4.9 &   35009.0 &   147.2   \\
50  &   2235.595    &   0.025   &   2258.889    &   0.486   &   25394.4 &   2.4 &   25325.9 &   30.3    \\
60  &   2064.884    &   0.023   &   2077.318    &   0.487   &   21110.7 &   2.2 &   21004.6 &   25.7    \\
70  &   1911.617    &   0.019   &   1918.765    &   0.366   &   17894.4 &   1.9 &   17820.4 &   18.3    \\
80  &   1776.884    &   0.016   &   1780.591    &   0.253   &   15420.0 &   1.6 &   15355.9 &   15.8    \\
90  &   1658.764    &   0.015   &   1660.888    &   0.209   &   13475.1 &   1.5 &   13390.6 &   14.0    \\
100 &   1554.961    &   0.014   &   1556.202    &   0.158   &   11911.3 &   1.3 &   11864.8 &   12.3    \\
120 &   1381.672    &   0.023   &   1382.009    &   0.142   &   9565.1  &   0.9 &   9535.6  &   10.0    \\
140 &   1243.134    &   0.021   &   1243.047    &   0.127   &   7898.0  &   0.9 &   7874.3  &   8.0 \\
160 &   1129.900    &   0.019   &   1129.704    &   0.115   &   6660.6  &   0.7 &   6638.7  &   6.9 \\
180 &   1035.554    &   0.017   &   1035.134    &   0.107   &   5709.6  &   0.7 &   5694.2  &   6.1 \\
200 &   955.678 &   0.016   &   955.327 &   0.099   &   4958.1  &   0.6 &   4941.1  &   5.0 \\
220 &   887.122 &   0.015   &   886.824 &   0.089   &   4352.0  &   0.5 &   4338.9  &   4.6 \\
240 &   827.600 &   0.014   &   827.395 &   0.086   &   3856.0  &   0.5 &   3844.2  &   4.2 \\
260 &   775.400 &   0.014   &   775.123 &   0.081   &   3439.4  &   0.5 &   3428.1  &   3.8 \\
273.16  &   744.301 &   0.047   &   744.037 &   0.077   &   3203.0  &   1.7 &   3199.1  &   3.2 \\
300 &   687.958 &   0.044   &   687.824 &   0.072   &   2790.3  &   1.6 &   2784.5  &   3.0 \\
400 &   534.648 &   0.035   &   534.518 &   0.057   &   1786.1  &   1.1 &   1783.9  &   1.9 \\
500 &   434.694 &   0.030   &   434.623 &   0.047   &   1227.8  &   0.8 &   1226.2  &   1.4 \\
750 &   290.337 &   0.023   &   290.245 &   0.034   &   566.4   &   0.6 &   568.2   &   0.9 \\
1000    &   212.806 &   0.020   &   212.828 &   0.027   &   290.2   &   0.5 &   289.7   &   0.6 \\
1500    &   131.828 &   0.018   &   131.821 &   0.022   &   73.1    &   0.4 &   72.5    &   0.4 \\
2000    &   90.526  &   0.017   &   90.527  &   0.019   &   -4.3    &   0.3 &   -4.4    &   0.4 \\
    \botrule
  \end{tabular}
\end{table}

\begin{figure}[htb]
  \includegraphics[width=\linewidth]{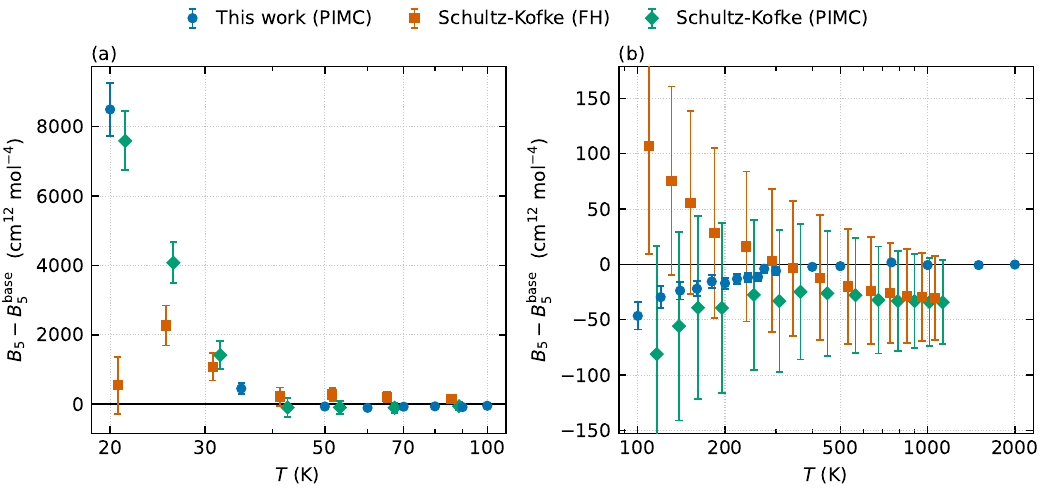}  
  \caption{$B_5$ for ${}^4$He. The baseline is given by the values obtained in this work using the FH
    approach (see Table~\ref{tab:He_B4-B5}). Blue
    circles: PIMC values from this work. Vermilion squares: FH values from
    Ref.~\cite{Schultz19}. Green diamonds: PIMC values from Ref.~\cite{Schultz19}. Some datasets
    have been slightly shifted in temperature for the sake of readability. The error bars report the
    standard ($k=1$) uncertainty of the Monte Carlo calculations. In the case of data from
    Ref.~\cite{Schultz19}, the error bars also include the uncertainty propagated from the potentials.}
  \label{fig:He_diff5}
\end{figure}

Table~\ref{tab:He_B4-B5} reports also the values of $B_5$ for ${}^4$He, which are plotted in
Fig.~\ref{fig:He_diff5}, together with the semiclassical and PIMC values computed in
Ref.~\cite{Schultz19}.
Semiclassical and PIMC values agree at temperatures of 273.16~K and above. Between 50 and 260~K the
PIMC values are lower by 0.3--0.6\%, whereas at 35~K and below they are higher, by 24\% at 20~K.
Agreement with the literature results is quite good, considering that the values reported in
Ref.~\cite{Schultz19} do not take into account contributions from the four-body potential, which
amount to $\approx 30$~cm${}^{12}$~mol${}^{-4}$.

\begin{figure}[htb]
  \includegraphics[width=\linewidth]{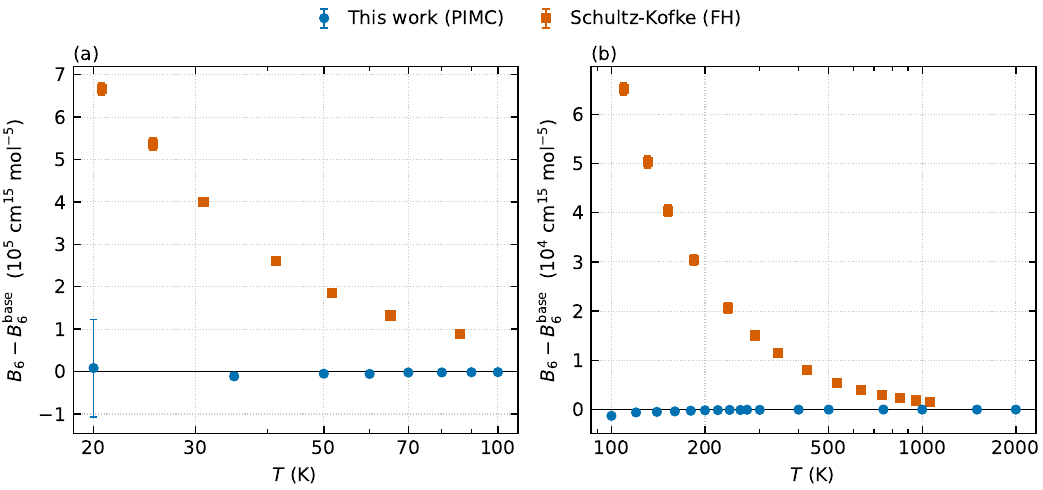}  
  \caption{$B_6$ for ${}^4$He. The baseline is given by the values obtained in this work using the FH
    approach (see Table~\ref{tab:He_B6-B7}). Blue
    circles: PIMC values from this work. Vermilion squares: FH values from
    Ref.~\cite{Schultz19}. The error bars report the standard ($k=1$) uncertainty of the Monte Carlo
    calculations. In the case of data from
    Ref.~\cite{Schultz19}, the error bars (often smaller than or comparable to the size of the
    symbols) also include the uncertainty propagated from the potentials.}
  \label{fig:He_diff6}
\end{figure}

Table~\ref{tab:He_B6-B7} reports also the values of $B_6$ for ${}^4$He, which are also plotted in
Fig.~\ref{fig:He_diff6}. The semiclassical and PIMC values computed for this work agree at 500~K and above. Between 50 and
400~K the PIMC values are lower by 1--5\%, while at lower temperatures the PIMC uncertainty is too
large to resolve a difference. For $B_6$, PIMC calculations become
quite demanding, especially at low temperatures, where a large number of imaginary-time slices $P$
is needed. As a consequence, due to limitations in the computational resources available, the
statistical uncertainty of $B_6$ is notably larger than for lower virial coefficients.

Surprisingly, we observe a significant discrepancy between our computed values for $B_6$ and the
semiclassical values reported in Ref.~\cite{Schultz19}. For example, at 500~K
Ref.~\cite{Schultz19} reports $B_6 = 4070 \pm 650$~cm${}^{15}$~mol${}^{-5}$, where the uncertainty is
dominated by that propagated from the potentials (the statistical one is only
5.6~cm${}^{15}$~mol${}^{-5}$), whereas we obtain $-1377.5 \pm 2.6$~cm${}^{15}$~mol${}^{-5}$ (FH) and
$-1384.2 \pm 3.4$~cm${}^{15}$~mol${}^{-5}$ (PIMC), with statistical uncertainties only.
This discrepancy cannot be attributed
either to the different potentials used in the two calculations, or to the missing four-body
contribution, especially in light of the good agreement for $B_4$ and $B_5$, as well as $B_7$ to be
discussed below.

\begin{table}[htb]
  \centering
  \caption{Sixth and seventh virial coefficients of ${}^4$He, in cm$^{15}$\,mol$^{-5}$ and
    cm$^{18}$\,mol$^{-6}$, respectively, from the semiclassical FH approach of Sec.~\ref{sec:FH} and
    from PIMC, together with the standard statistical uncertainties $u$ from the Monte Carlo
    calculations. All values include the pair and three-body contributions. The four-body
    contributions to $B_6$ and $B_7$ are not included. The four-body contribution to $B_6$ is
    estimated to be $\sim 400 \pm  50$~cm${}^{15}$~mol${}^{-5}$ at temperatures $\gtrsim
    150$~K. Uncertainties do not include the uncertainties propagated from the potentials.}
  \label{tab:He_B6-B7}
  \footnotesize
  \setlength{\tabcolsep}{4pt}
  \setlength{\aboverulesep}{0pt}
  \setlength{\belowrulesep}{0pt}
  \renewcommand{\arraystretch}{1.15}
  \begin{tabular}{r|rrrr|rrrr}
    \toprule
    & \multicolumn{4}{c|}{$B_6$} & \multicolumn{4}{c}{$B_7$} \\
    $T$ (K) & FH & $u$(FH) & PIMC & $u$(PIMC) & FH & $u$(FH) & PIMC & $u$(PIMC) \\
    \midrule
    20  &   1025861.3   &   895.4   &   1034198.2   &   114457.5    &   14426575.9  &   249679.8    &   -9626071    &   46871758    \\
    35  &   408260.9    &   67.8    &   396998.6    &   6894.7  &   2484730.7   &   6892.0  &       &       \\
    50  &   213605.6    &   39.5    &   208582.7    &   1792.6  &   867062.8    &   1184.4  &   766205  &   161223  \\
    60  &   152535.9    &   23.0    &   146989.8    &   778.4   &   476238.1    &   609.5   &       &       \\
    70  &   114160.2    &   16.1    &   112025.0    &   471.6   &   264911.6    &   401.4   &       &       \\
    80  &   88332.8 &   11.4    &   86299.1 &   286.9   &   142145.2    &   299.7   &       &       \\
    90  &   70053.5 &   8.7 &   68443.9 &   198.1   &   67234.2 &   230.7   &       &       \\
    100 &   56641.3 &   6.9 &   55371.9 &   161.5   &   19951.1 &   179.0   &   8974    &   9492    \\
    120 &   38627.4 &   5.6 &   38038.4 &   81.7    &   -30883.6    &   114.8   &       &       \\
    140 &   27391.9 &   4.2 &   26920.7 &   56.7    &   -52780.4    &   77.0    &   -56483  &   2991    \\
    160 &   19947.8 &   3.4 &   19566.9 &   40.0    &   -61804.8    &   57.9    &   -65352  &   2035    \\
    180 &   14770.9 &   2.7 &   14533.7 &   28.1    &   -64529.6    &   45.0    &       &       \\
    200 &   11043.6 &   2.3 &   10884.1 &   22.5    &   -64097.2    &   37.1    &   -65182  &   1020    \\
    220 &   8291.5  &   2.0 &   8172.3  &   17.5    &   -62093.4    &   31.1    &       &       \\
    240 &   6206.5  &   1.7 &   6134.0  &   13.2    &   -59409.7    &   26.9    &       &       \\
    260 &   4605.1  &   1.5 &   4519.7  &   11.0    &   -56358.7    &   23.8    &       &       \\
    273.16  &   3751.6  &   5.3 &   3715.8  &   10.5    &   -54924.3    &   40.3    &   -54366  &   429 \\
    300 &   2362.9  &   4.7 &   2305.7  &   8.6 &   -50779.9    &   35.7    &   -49610  &   315 \\
    400 &   -362.4  &   3.3 &   -381.6  &   5.0 &   -37752.7    &   24.5    &   -37579  &   151 \\
    500 &   -1377.5 &   2.6 &   -1384.2 &   3.4 &   -28594.7    &   18.2    &   -28092  &   85  \\
    750 &   -1891.9 &   1.7 &   -1888.9 &   1.9 &   -15744.9    &   9.8 &       &       \\
    1000    &   -1741.9 &   1.3 &   -1738.8 &   1.4 &   -9591.6 &   6.0 &   -9490   &   18  \\
    1500    &   -1296.0 &   0.8 &   -1294.0 &   0.7 &   -4214.9 &   2.6 &       &       \\
    2000    &   -963.8  &   0.6 &   -962.9  &   0.5 &   -2073.4 &   1.4 &       &       \\
    \botrule
  \end{tabular}
\end{table}

\begin{figure}[htb]
  \includegraphics[width=\linewidth]{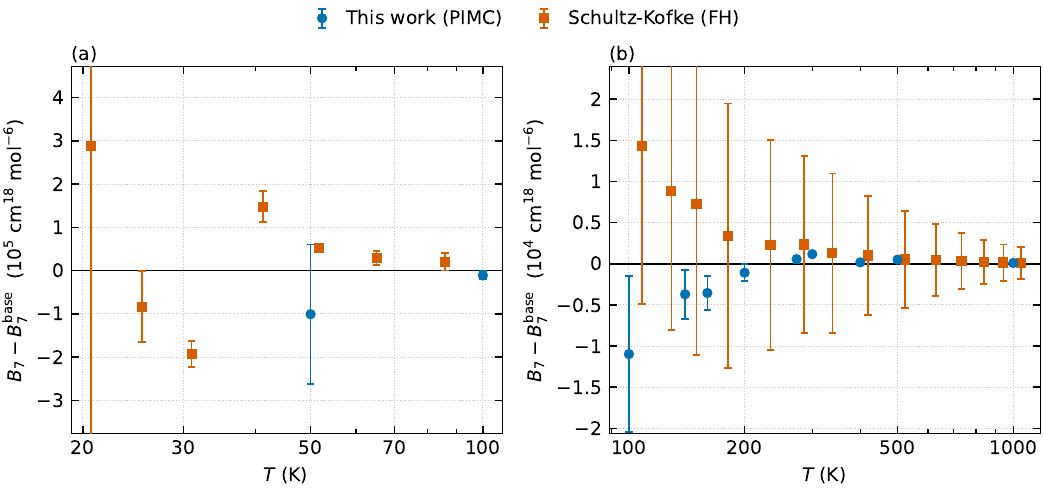}  
  \caption{$B_7$ for ${}^4$He. The baseline is given by the values obtained in this work using the FH
    approach (see Table~\ref{tab:He_B6-B7}). Blue
    circles: PIMC values from this work. Vermilion squares: FH values from
    Ref.~\cite{Schultz19}. Some datasets have been slightly shifted in temperature for the sake of
    readability. The error bars report the standard ($k=1$) uncertainty of the Monte Carlo
    calculations. In the case of data from
    Ref.~\cite{Schultz19}, the error bars also include the uncertainty propagated from the potentials.}
  \label{fig:He_diff7}
\end{figure}

Table~\ref{tab:He_B6-B7} and Fig.~\ref{fig:He_diff7} report the values of $B_7$ computed in this
work. Limitations in the available computational
resources prevented us from computing PIMC values of $B_7$ at the same temperatures as for the other
cases. At 273.16~K and below, the semiclassical and PIMC values agree within the comparatively large PIMC
uncertainties. At higher temperatures the PIMC values are higher by 0.5--2.3\%; the differences at
300, 500, and 1000~K amount to 4--6 combined standard uncertainties. These differences originate from the
pair contribution. They are consistent with the trend observed for the lower-order coefficients, for
which the temperature above which the FH approximation agrees with the PIMC results increases with
the order, from about 120~K for $B_4$ to 270~K for $B_5$ and 500~K for $B_6$. For $B_7$, quantum
effects beyond the FH approximation appear to remain significant up to at least 1000~K, where they
amount to about 1\% of $B_7$. A reasonably good agreement with the
results reported in Ref.~\cite{Schultz19} is observed, with small systematic differences attributable to the
difference in the pair and three-body potentials. This observation suggests that
the discrepancy in $B_6$ originates from the values reported in Ref.~\cite{Schultz19}.

For the sake of completeness, we report in Table~\ref{tab:He_B8} the semiclassical values for $B_8$
for ${}^4$He.

\begin{tableorg}[htb]
  \centering
  \caption{Eighth virial coefficients of ${}^4$He in cm$^{21}$\,mol$^{-7}$ from the semiclassical FH
    approach of Sec.~\ref{sec:FH}, together with the standard statistical uncertainties $u$ from the
    Monte Carlo calculations. All values include the pair and three-body contributions. The
    four-body contribution to $B_8$ is not included. Uncertainties do not include the uncertainties
    propagated from the potentials.}
  \label{tab:He_B8}
  \footnotesize
  \setlength{\tabcolsep}{4pt}
  \setlength{\aboverulesep}{0pt}
  \setlength{\belowrulesep}{0pt}
  \renewcommand{\arraystretch}{1.15}
  \begin{tabular}{r|rr}
    \toprule
    $T$ (K) & FH & $u$(FH) \\
    \midrule
    20  &   11003045    &   75254867   \\
    35  &   998315  &   1202850   \\
    50  &   -3153159    &   127581   \\
    60  &   -3383300    &   56825   \\
    70  &   -3174859    &   32782   \\
    80  &   -2836317    &   22157   \\
    90  &   -2503759    &   15763   \\
    100 &   -2198165    &   12143   \\
    120 &   -1690959    &   4446   \\
    140 &   -1331425    &   2666   \\
    160 &   -1066558    &   1899   \\
    180 &   -868302 &   1406   \\
    200 &   -716922 &   1127   \\
    220 &   -598965 &   933   \\
    240 &   -505565 &   792   \\
    260 &   -430401 &   680   \\
    273.16  &   -407386 &   762   \\
    300 &   -334268 &   599   \\
    400 &   -173346 &   299   \\
    500 &   -97513  &   178   \\
    750 &   -25899  &   69   \\
    1000    &   -4867   &   42   \\
    1500    &   5166    &   30   \\
    2000    &   6011    &   23   \\
    \botrule
  \end{tabular}
\end{tableorg}

\clearpage

\section{Conclusions}
\label{sec:conclusions}

We have extended the hypertree expansion of Hellmann and Bich~\cite{Hellmann11} for the virial
coefficients to quantum systems, using the path-integral formulation with Boltzmann statistics. The
extension rests on a single observation: when the molecule shared by two hyperedges has internal
degrees of freedom, as for flexible molecules and for the ring polymers that represent quantum
particles, each hypertree must be evaluated with independent internal configurations of the shared
molecule, an approach that is represented by the proper colorings of its hyperedges. The
resulting expression, Eq.~(\ref{eq:Bn_families}), holds at any order, makes no assumption on the
nature of the particles or on the number of their internal degrees of freedom, and neglects only
exchange effects. Although the applications presented here concern atoms, the same formalism
applies without modification to rigid and flexible molecules. The sum over colored hypertrees can
be evaluated by a recursion over subsets of molecules that avoids the enumeration of the
hypertrees and introduces no catastrophic cancellation.

The implementation has been validated in two independent ways. First, the path-integral values agree
with semiclassical Feynman--Hibbs values computed with the original code implementing the
Hellmann--Bich formulation~\cite{Hellmann11} that was used in
Refs.~\cite{Jaeger11_Ar,Hellmann17,ElHawary19,Hellmann22} and a new code to 
calculate the quantum corrections to the nonadditive three-body and nonadditive four-body
contributions: for neon, where quantum 
effects are small, the two sets of $B_5$ and $B_6$ values agree at nearly all temperatures, and
for helium the values of $B_4$, $B_5$, and $B_6$ agree closely at high temperatures. For $B_7$,
differences of up to about 2\% remain at 300~K and above. Second, our
path-integral values of $B_4$ and $B_5$ for helium agree with those obtained with independent
implementations of the path-integral formulae~\cite{Schultz19,Garberoglio21,Wheatley23}.

Besides validating the method, our calculations provide new reference data: path-integral values of
$B_5$ and $B_6$ for neon, path-integral values of $B_6$ and $B_7$ for ${}^4$He, and semiclassical
values of $B_8$ for ${}^4$He. The values of $B_6$, $B_7$, and $B_8$ for ${}^4$He do not include the
four-body contribution, which for $B_6$ is estimated to be about 400~cm${}^{15}$~mol${}^{-5}$ at
temperatures above 150~K and is therefore not negligible at high temperatures.
The comparison between path-integral and semiclassical values shows
that the Feynman--Hibbs approach is adequate for neon over most of the temperature range
considered. For helium, significant deviations appear below about 120~K for $B_4$, 270~K for $B_5$,
and 500~K for $B_6$, and are still present at 1000~K for $B_7$; their sign depends on the order and
on the temperature.

Our values of $B_4$, $B_5$, and $B_7$ for helium agree with those of Ref.~\cite{Schultz19}, but our
values of $B_6$ differ significantly from them. Since this difference cannot be explained by the
different potentials or by the missing four-body contribution, we believe that the published values
of $B_6$ may be affected by an error. This finding illustrates the importance of independent
validation: high-order virial coefficients result from long Monte Carlo simulations performed with
complex codes, where errors can easily go unnoticed, and the most reliable check of such results is
their reproduction with independent implementations, ideally based on different methods. A general
formalism such as the one presented here makes these cross-checks easier to perform.  The data
generated for this calculation, including a breakdown of the values of $B_n$ in
Tables~\ref{tab:Ne_Bn}, \ref{tab:He_B4-B5}, \ref{tab:He_B6-B7}, and \ref{tab:He_B8} according to
Eqs.~(\ref{eq:Bn_semi}) and (\ref{eq:Bn_split}), is available from Zenodo~\cite{Zenodo_Bn}. The
Zenodo dataset might be updated in the future, with better converged values and/or more extensive
temperature coverage.

\section*{Acknowledgments}

We dedicate this work to the memory of Bogumi{\l} Jeziorski. G.G. had the pleasure of collaborating
with Bogumi{\l} on the calculation of the third density and dielectric virial coefficients of helium
and was particularly struck by his scientific rigor and gentle manner. R.H. gratefully recalls his
discussions with Bogumi{\l} on the polarizability of neon.

Parts of the derivations, the explanatory figures, and the literature search were developed in
discussion with Claude (Opus 5.5, Anthropic), an AI model which was also used as coding assistant
for debugging and testing. All results, derivations, and references were checked by the authors, who
take full responsibility for the content.
G.G. is grateful to the University of Trento for a generous allocation of computing time on their HPC
cluster.
R.H. used computational resources (HPC cluster HSUper) provided by the project hpc.bw, funded by dtec.bw -
Digitalization and Technology Research Center of the Bundeswehr. dtec.bw is funded by the European
Union - NextGenerationEU.

\section*{Declarations}

\begin{itemize}
\item {\bf Funding.} The authors received no specific grant for this work. Computational
  resources were provided as stated in the Acknowledgments.
\item {\bf Competing interests.} The authors have no competing interests to declare.
\item {\bf Data availability.} The data supporting the findings of this study are available within
  the article and on Zenodo~\cite{Zenodo_Bn}.
\item {\bf Code availability.} The computer codes used in this work are available from the authors
  upon reasonable request.
\end{itemize}

\appendix

\section{Proof of the Ursell formula}\label{app:a}

In order to see that Eq.~(\ref{eq:Z_of_b}) is a solution of (\ref{eq:b}), let us consider that a
splitting of the set of the first $N$ numbers can be represented by the number $m_k$ of subsets of
$k$ particles (occupation numbers), so that $N = \sum_k k m_k$. A given occupation $\{ m_k \}$ is associated with a
multiplicity
\begin{equation}
  \omega(\{ m_k \}) = N! \prod_{k=1}^N \frac{1}{(k!)^{m_k} m_k!},
  \label{eq:multiplicity}
\end{equation}
where the factor $(k!)^{m_k}$ comes from the fact that the order of the particles inside a cluster
does not matter and $m_k!$ takes into account the fact that clusters of the same size are
interchangeable. With these definitions, one can write
\begin{equation}  
  Z_N = \sum_{\{ m_k \}} \omega(\{ m_k \}) \prod_{k=1}^N (V b_k)^{m_k},
  \label{eq:ZN_part}
\end{equation}
and hence
\begin{align}
  \sum_{N=0}^\infty Z_N \frac{z^N}{N!} &=
  \prod_k \sum_{m_k} \frac{1}{m_k!} \left( \frac{V b_k z^k}{k!}\right)^{m_k}
  \nonumber \\
  &= \exp\left(V \sum_k \frac{b_k z^k}{k!} \right),
  \label{eq:proof1}
\end{align}
which is in fact (\ref{eq:b}). Notice that the presence of a sum over $N$ results in the fact that
one can consider the sum over $m_k$ as {\em unconstrained}. The sum over all possible occupations,
$\sum_{\{m_k\}}$ in Eq.~(\ref{eq:ZN_part}), is a shortened form of
\[
\sum_{\{m_k\}} = \sum_{m=1}^N \sum_{\substack{m_1,\dots,m_N\ge0\\ \sum_{k=1}^Nm_k=m\\ \sum_{k=1}^Nk\,m_k=N}}.
\]

The inverse formula, Eq.~(\ref{eq:b_of_Z}), is most conveniently derived by considering the logarithm
of Eq.~(\ref{eq:proof1}). Defining
\begin{equation}
y = \sum_{n=1}^\infty Z_n \frac{z^n}{n!},
\label{eq:y}  
\end{equation}
one has
\begin{equation}
  \ln(1+y) = \sum_{m=1}^\infty \frac{(-1)^{m-1}}{m} y^m =
  \sum_{k=1}^\infty \frac{V b_k}{k!} z^k,
\end{equation}
which can be solved by expanding $y^m$ using the {\em multinomial theorem} after truncating the sum
in Eq.~(\ref{eq:y}) up to $N$,
\begin{equation}
  y^m =
  \sum_{j_1+j_2+\cdots=m}m! \prod_{n=1}^N \frac{1}{j_n!} \Bigl(\frac{Z_n\,z^n}{n!}\Bigr)^{j_n},
  \label{eq:multinomial}
\end{equation}
and collecting the terms with the same $z^N$, with $N = \sum_n n j_n$ and $\sum_n j_n = m$ from
Eq.~(\ref{eq:multinomial}). Notice that in this case the admissible values of $j_n$ are the
occupations of a partition of a set of $N$ elements. The coefficient of the $z^N$ term turns out to be
\[
\sum_{m=1}^N \frac{(-1)^{m-1}}{m} \sum_{\{j_n\}} m! \prod_n \frac{1}{j_n! (n!)^{j_n}} Z_n^{j_n},
\]
which must equal $V b_N/N!$. Multiplying by $N!$, we obtain
\begin{equation}
  V b_N = \sum_m (-1)^{m-1} (m-1)! \sum_{\{j_n\}} \omega(\{j_n\}) \prod_{n=1}^N Z_n^{j_n}.
\end{equation}
Since $\omega(\{j_n\})$ is the number of splittings of a set $S$ of $N$ elements into
$j_n$ subsets of $n$ elements, the sum over the occupations $\{j_n\}$ weighted by $\omega$ is a sum
over all the splittings $\pi\in{\cal S}(S)$; for each of them $m=|\pi|$ and $\prod_n Z_n^{j_n} =
\prod_{B\in\pi} Z_{|B|}$, which gives Eq.~(\ref{eq:b_of_Z}).

\section{$B_n$ as a function of the cluster functions $b_k$}
\label{app:Bn}

We begin by recalling that Cauchy's integral formula applied to the series
$f(x)=\sum_{k \ge 0} f_k x^k$ near $x=0$ enables one to extract $f_k$ as
\begin{equation}
f_k=\frac{1}{2\pi i}\oint\frac{f(x)}{x^{k+1}}\,\dd x.
\label{eq:ph-cauchy}
\end{equation}
This equation enables writing $B_n$ from the virial expansion Eq.~(\ref{eq:virial}) as
\begin{equation}
B_n=\frac{1}{2\pi i}\oint \beta p \, \frac{\dd\rho}{\rho^{n+1}},
\end{equation}
and a change of variable to $z$ [see Eq.~(\ref{eq:rho})] followed by integration by parts gives
\begin{equation}
  B_n=\frac{1}{n}\,\frac{1}{2\pi i}\oint\frac{1}{\rho^{n}}\,\frac{\dd (\beta p)}{\dd z}\,\dd z
=\frac{1}{n}\,\frac{1}{2\pi i}\oint\frac{\dd z}{z\,\rho^{n-1}}.
\end{equation}
At this point, we can factor out the ideal case with
\begin{equation}
\rho=z\,\psi(z),\qquad
\psi(z)=1+x(z),\qquad
x(z)=\sum_{k\ge1}\frac{b_{k+1}}{k!}\,z^k ,
\label{eq:x}
\end{equation}
resulting in
\begin{equation}
B_n=\frac1n\,\frac{1}{2\pi i}\oint\frac{\bigl(1+x(z)\bigr)^{-(n-1)}}{z^{n}}\,\dd z .
\label{eq:ph-Bn-psi}
\end{equation}
Finally, we can use the Taylor expansion
\begin{equation}
\begin{split}
  (1+x)^{-(n-1)} &= \sum_{m\ge0}(-1)^m\,\frac{(n-1)\,n\,(n+1)\cdots(n+m-2)}{m!}\,x^m \\
  &= \sum_{m\ge0}(-1)^m\,\frac{(n+m-2)!}{(n-2)!\,m!}\,x^m ,
\end{split}
\end{equation}
and the multinomial theorem of Eq.~(\ref{eq:multinomial}) applied to Eq.~(\ref{eq:x}) to arrive
directly at Eq.~(\ref{eq:Bn}).

\section{The weights of the hypertrees}
\label{app:weights}

We prove that the coefficient $\Omega_n(\{m_k\})$ of Eq.~(\ref{eq:Bn}) is the sum of the weights of
Eq.~(\ref{eq:hypertree_w}) over the labeled hypertrees with the same $\{m_k\}$,
\begin{equation}
  \sum_{{\cal T}:\,\{m_k\}} \prod_{v=1}^n (\deg_v-1)! = \Omega_n(\{m_k\}),
  \label{eq:claim}
\end{equation}
which, together with Eq.~(\ref{eq:Bn}), gives Eq.~(\ref{eq:B_hypertree}). The proof has three
steps: we redraw each hypertree as an ordinary tree with two kinds of nodes; we use a classical
result for the number of such trees; and we show that the weights $(\deg_v-1)!$ cancel exactly the
dependence on how the hinges are placed, leaving an elementary count.

\begin{figure}[htb]
\centering
\begin{tikzpicture}[scale=1.0,cl/.style={rectangle,fill=black,inner sep=0pt,minimum size=7pt}]
  \begin{scope}[shift={(0,0)}]
    \sqc \HE{p1}{p2} \HE{p1}{p3} \HE{p1}{p4} \sqv
    \node[hv] (v1) at (0.5,-1.2) {1};
    \node[cl] (a) at (-0.1,-1.95) {}; \node[cl] (b) at (0.5,-1.95) {}; \node[cl] (c) at (1.1,-1.95) {};
    \node[hv] (v2) at (-0.1,-2.7) {2}; \node[hv] (v3) at (0.5,-2.7) {3}; \node[hv] (v4) at (1.1,-2.7) {4};
    \draw[thick] (v1)--(a)--(v2) (v1)--(b)--(v3) (v1)--(c)--(v4);
    \node[font=\small] at (0.5,-3.3) {(a) star};
  \end{scope}
  \begin{scope}[shift={(3.2,0)}]
    \sqc \HE{p1}{p2} \HE{p2}{p3} \HE{p3}{p4} \sqv
    \node[hv] (v1) at (-0.1,-1.25) {1}; \node[cl] (a) at (0.5,-1.25) {}; \node[hv] (v2) at (1.1,-1.25) {2};
    \node[cl] (b) at (1.1,-1.95) {};
    \node[hv] (v3) at (1.1,-2.65) {3}; \node[cl] (c) at (0.5,-2.65) {}; \node[hv] (v4) at (-0.1,-2.65) {4};
    \draw[thick] (v1)--(a)--(v2)--(b)--(v3)--(c)--(v4);
    \node[font=\small] at (0.5,-3.3) {(b) path};
  \end{scope}
  \begin{scope}[shift={(6.4,0)}]
    \sqc \HT{p1}{p2}{p3} \HE{p1}{p4} \sqv
    \node[hv] (v2) at (0.0,-1.25) {2}; \node[hv] (v3) at (1.0,-1.25) {3};
    \node[cl] (a) at (0.5,-1.75) {};
    \node[hv] (v1) at (0.5,-2.3) {1}; \node[cl] (b) at (1.05,-2.65) {}; \node[hv] (v4) at (1.6,-2.65) {4};
    \draw[thick] (v2)--(a)--(v3) (a)--(v1)--(b)--(v4);
    \node[font=\small] at (0.5,-3.3) {(c) triplet + pair};
  \end{scope}
  \begin{scope}[shift={(9.6,0)}]
    \sqc \HE{p1}{p2} \HE{p2}{p3} \HE{p3}{p4} \HE{p4}{p1} \sqv
    \node[hv] (v1) at (0,-1.25) {1}; \node[hv] (v2) at (1,-1.25) {2}; \node[hv] (v3) at (1,-2.65) {3}; \node[hv] (v4) at (0,-2.65) {4};
    \node[cl] (a) at (0.5,-1.25) {}; \node[cl] (b) at (1,-1.95) {}; \node[cl] (c) at (0.5,-2.65) {}; \node[cl] (d) at (0,-1.95) {};
    \draw[thick] (v1)--(a)--(v2)--(b)--(v3)--(c)--(v4)--(d)--(v1);
    \node[font=\small] at (0.5,-3.3) {(d) ring};
  \end{scope}
\end{tikzpicture}
\caption{Top: three hypertrees on four particles, (a)--(c), and four pairs forming a ring, (d).
  Bottom: the corresponding bipartite graphs, with a white circle for each particle, a black
  square for each hyperedge, and a line for each particle in each hyperedge. The graph is a tree
  if and only if the hyperedges form a hypertree.}
\label{fig:bipartite}
\end{figure}
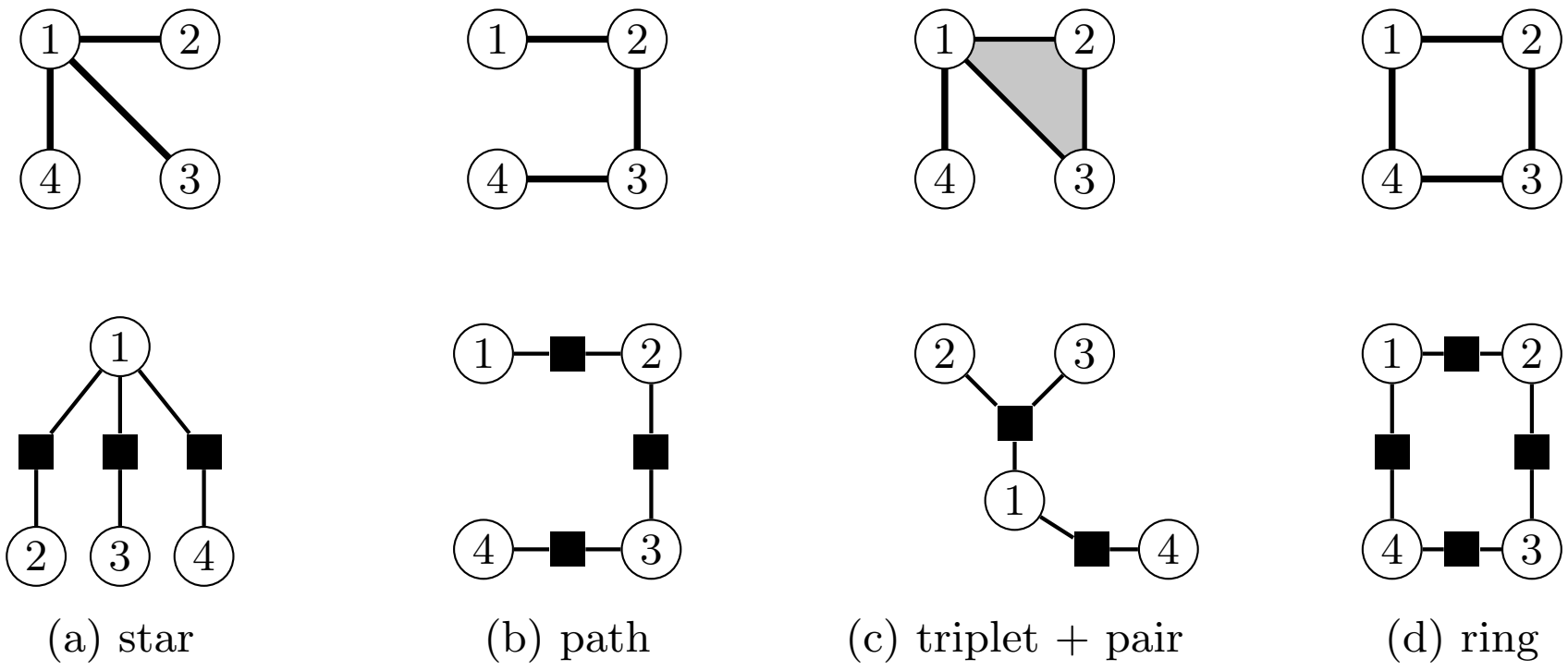

A hypertree can be drawn as a graph with a white circle for each particle, a black square for each
hyperedge, and a line joining each particle to every hyperedge that contains it
(Fig.~\ref{fig:bipartite}), so that circle $v$ has $\deg_v$ lines and square $e$ has $|e|$ lines.
Attaching a new hyperedge at one vertex already placed, as in Sec.~\ref{sec:virial}, adds a square
joined to one existing circle and $|e|-1$ new circles joined only to that square: since every new
node comes with a single new line, the graph is a tree. Conversely, any such tree can be taken
apart by repeatedly removing a square together with the circles that belong only to it, which
reverses the construction, while a loop of hyperedges would be a closed path in the graph
[Fig.~\ref{fig:bipartite}(d)]. To count these trees, it is convenient to give names to the $m$
hyperedges: since two hyperedges of a hypertree are never identical, every hypertree can be named
in $\prod_k m_k!$ ways once the size of each named hyperedge is fixed. The number of trees with
named hyperedges and a given number of lines at every node is~\cite{Moon70}
\begin{equation}
  N = \frac{(m-1)!}{\prod_{v} (\deg_v-1)!}\,\frac{(n-1)!}{\prod_{e} (|e|-1)!} .
  \label{eq:moon}
\end{equation}

Multiplying Eq.~(\ref{eq:moon}) by the weight $\prod_v(\deg_v-1)!$, the factorials of the degrees
cancel,
\begin{equation}
  N \prod_{v} (\deg_v-1)! = \frac{(m-1)!\,(n-1)!}{\prod_{e} (|e|-1)!} .
  \label{eq:cancel}
\end{equation}
This is the key point of the proof: with the weights of Eq.~(\ref{eq:hypertree_w}), every way of
distributing the hinges among the particles gives the same contribution. For the three pairs of
$B_4$ ($n=4$, $m=3$), for instance, the right-hand side equals 12 for every choice of the degrees
and, after dividing by the $3!$ ways of naming the pairs, each choice contributes 2: the degrees
$(3,1,1,1)$ correspond to one star of weight 2, and the degrees $(2,2,1,1)$ to two paths of weight
1 (see Fig.~\ref{fig:B4}).

It remains to count the possible choices of the degrees. Every particle belongs to at least one
hyperedge, and counting the lines from both sides gives $\sum_v \deg_v = \sum_e |e| = n+m-1$,
where we used Eq.~(\ref{eq:constraint}); the excess degrees $\deg_v-1$ therefore add up to $m-1$.
The number of ways of distributing $m-1$ identical objects among $n$ particles is
$(n+m-2)!/[(n-1)!\,(m-1)!]$: for $B_4$, these are the four choices of the type $(3,1,1,1)$ and the
six of the type $(2,2,1,1)$, giving $4\times2+6\times2=20$. In general, multiplying by
Eq.~(\ref{eq:cancel}), dividing by the $\prod_k m_k!$ ways of naming the hyperedges, and using
$\prod_e(|e|-1)!=\prod_k(k!)^{m_k}$, the left-hand side of Eq.~(\ref{eq:claim}) becomes
\[
  \frac{(n+m-2)!}{\prod_{k=1}^{n-1} m_k!\,(k!)^{m_k}} = \Omega_n(\{m_k\}),
\]
which proves Eq.~(\ref{eq:claim}).

\bibliography{Bn-quantum}

\end{document}